\documentclass[lettersize,journal]{IEEEtran}

\usepackage{ifpdf}

\usepackage{amsmath,amssymb,amsfonts}
\usepackage{algorithmic}
\usepackage{array}

\usepackage{textcomp}
\usepackage{xcolor}
\usepackage{enumitem}
\usepackage{bm} 
\usepackage{cite}
\usepackage{algorithm}
\usepackage{mathrsfs}
\usepackage{makecell}  
\usepackage{amsmath}   
\usepackage{graphicx}
\usepackage{subcaption} 
\usepackage{stfloats}
\usepackage{url}
\usepackage{verbatim}
\def\BibTeX{{\rm B\kern-.05em{\sc i\kern-.025em b}\kern-.08em
    T\kern-.1667em\lower.7ex\hbox{E}\kern-.125emX}}
\usepackage{balance}
\newcommand{\figureref}[1]{Fig.~\ref{#1}}

\begin{document}
\title{Sparsity-Exploiting and Beam-Squint-Compensated Hybrid Precoding for XL-MIMO AFDM ISAC Systems\\
\thanks{

Jun Zhu, Yin Xu, Aimin Tang, Dazhi He, Yunfeng Guan, and Wenjun Zhang are from Shanghai Jiao Tong University, Shanghai, 200240, China. Qu Luo is with the 5G \& 6G Innovation Centre, University of Surrey, U. K. The corresponding author is Yin Xu (e-mail: xuyin@sjtu.edu.cn).

}
}
\author{
    \IEEEauthorblockN{Jun Zhu, Yin Xu, \textit{Senior Member, IEEE},  Aimin Tang, \textit{Senior Member, IEEE}, Qu Luo, \textit{Member, IEEE},\\ Dazhi He, \textit{Fellow, IEEE}, Yunfeng Guan, Wenjun Zhang, \textit{Fellow, IEEE}\\  }
}

\maketitle

\begin{abstract}
Affine frequency division multiplexing (AFDM) is a promising chirp-assisted multicarrier waveform for high-mobility communications. Meanwhile, extremely large-scale multiple-input multiple-output (XL-MIMO) integrated sensing and communication (ISAC) systems provide unprecedented spectral efficiency and high-precision sensing capabilities. Integrating AFDM into XL-MIMO systems therefore holds great potential for reliable high-mobility communication and enhanced ISAC performance. However, this  integration faces several fundamental challenges, including the  computational complexity of high-dimensional precoding, and wideband beam squint. To address these issues, we propose a novel sparsity-exploiting and beam-squint-compensated hybrid precoding scheme for XL-MIMO AFDM-ISAC systems. Specifically, to mitigate the prohibitive computational complexity, we leverage AFDM channel sparsity to develop a low-complexity digital precoding algorithm based on the preconditioned conjugate gradient (PCG) method. Furthermore, to compensate for the beam squint effect arising from the chirp-induced frequency variations of AFDM, we introduce an analog precoding scheme incorporating true-time delays (TTDs) and phase shifters (PSs). Through a Taylor expansion-based formulation, we mathematically characterize and optimize the trade-off between array gain. Simulation results show that the  hybrid precoding reduces   digital-precoding  complexity  and mitigates  beam squint under the considered hardware constraints. We show that the proposed sparsity-aware PCG scheme reduces the complexity of digital precoding by 91.4\%, while the proposed beam-squint compensation can boost array gain to approximately 3.5 times its uncompensated value.
\end{abstract}


\section{Introduction}
\IEEEPARstart{I}{ntegrated} sensing and communication (ISAC) is a key  {capability in the} IMT-2030  {framework for} sixth-generation  {wireless systems~}\cite{ITU2023IMT2030, 10529727, 10663787}. Typical ISAC application scenarios include unmanned aerial vehicles, electric vertical take-off and landing aircraft, and so on~\cite{b3, 10536135,9565357}. However, rapidly time-varying channels pose  {significant} challenges in these environments~\cite{b5, 10909646}. Traditional multicarrier systems primarily rely on orthogonal frequency division multiplexing (OFDM). However, OFDM is highly susceptible to Doppler frequency offsets (DFOs) and Doppler spread in fast-fading environments. Such impairments  {can substantially increase the error rate}, limiting OFDM  {performance} in highly dynamic  {scenarios~}\cite{b10,luo2026towards}.

 {Various} multicarrier waveforms have been explored for reliable communication  {in} high-mobility  {environments}. For example, orthogonal time frequency space (OTFS) modulation was proposed in~\cite{8424569}, which  {maps} information  {symbols} in the delay-Doppler domain instead of the conventional time-frequency domain.     OTFS
 has demonstrated superior error performances
over OFDM in high-mobility scenarios over doubly selective channel~\cite{b47}. However, the 2D structure of OTFS
requires radical change of the transceivers (compared to that of OFDM), and  introduce additional  computational complexity~\cite{b38, b39, 10791414}. As  {an} alternative, affine frequency division multiplexing (AFDM) enables reliable communication over rapidly time-varying channels while achieving a more favorable trade-off between implementation complexity and OFDM compatibility~\cite{11654165, 11391548, 11556327}.   {Using} the discrete affine Fourier transform  {(DAFT), which is} governed by pre-chirp and post-chirp parameters, AFDM multiplexes information symbols onto multiple orthogonal chirped subcarriers~\cite{b12}. By tuning these chirp parameters according to the channel delay-Doppler profile, AFDM  {can separate propagation paths in the DAFT domain and achieve} full diversity  {under suitable channel and chirp-parameter conditions~}\cite{b12}. Furthermore, since the DAFT can be decomposed into a  {discrete Fourier transform (}DFT{)} between two diagonal chirp matrices, AFDM can be efficiently implemented using conventional fast Fourier transform and inverse fast Fourier transform modules together with low-complexity chirp multiplications, thereby retaining a high degree of compatibility with existing OFDM transceiver architectures\cite{b20}. 

Building on these advantages, AFDM has been extended to multiple-input multiple-output (MIMO) architectures to further exploit spatial multiplexing and diversity gains. For instance, channel-estimation studies have shown that MIMO-AFDM systems can achieve full diversity~\cite{b22}. In~\cite{b25}, the authors develop a  {variational-inference-based} sparse-graph receiver that exploits MIMO-AFDM channel sparsity for low-complexity joint detection and low-density parity-check decoding. In~\cite{11299439}, the authors propose a multi-domain generalized index modulation-aided MIMO-AFDM scheme that improves spectral efficiency through spatial-domain and DAFT-domain index activation, along with a low-complexity weighted coordinate descent detector. Overall, these studies demonstrate that MIMO-AFDM can provide high diversity and spectral efficiency.

To further expand the spatial degrees of freedom available, recent research has considered extremely large-scale MIMO (XL-MIMO) configurations~\cite{10791414}. Owing to their extremely large array apertures, XL-MIMO systems may operate in the radiative near-field region \cite{OCDMisac}, where spherical-wavefront-aware beamforming can provide finer spatial resolution and potentially improve spectral efficiency and system throughput~\cite{9738442,10545312}. In this context, AFDM has been extended to XL-MIMO systems in~\cite{b24}, where randomized Kaczmarz algorithm (rKA)-based precoding was developed to mitigate  {multiuser} interference (MUI) with low computational complexity and negligible performance loss. The resulting XL-MIMO-AFDM framework was also reported to achieve higher spectral efficiency than its XL-MIMO-OFDM counterpart.

Beyond communication-only applications, the delay-Doppler-domain representation and chirp-based waveform structure of AFDM, together with the high spatial resolution provided by XL-MIMO, offer complementary advantages for ISAC. Consequently, XL-MIMO AFDM-ISAC systems have emerged as a promising research direction. Despite these advances, several important challenges remain, particularly in the design of digital and analog precoding for XL-MIMO AFDM-ISAC systems. On the digital-precoding side, large antenna arrays
and high-dimensional channels can lead to substantial
computational complexity. For OFDM-based large-scale
antenna systems, recursive convolutional precoding
has been proposed to avoid explicit matrix inversion
and reduce the number of inverse fast Fourier transform operations
\cite{Liu2016RecursivePrecoding}.
Low-complexity iterative precoding has also been
developed by exploiting spatial non-stationarity
in near-field XL-MIMO systems
\cite{Liu2026IterativePrecoding}. Reducing precoding complexity is equally important
for AFDM-based systems. Existing studies have explored
joint spatial-affine frequency-domain precoding
for MIMO-AFDM~\cite{11360097}, frequency-domain zero-forcing (ZF)
precoding~\cite{b23}, and a dual-quadratic programming formulation for
AFDM symbol-level precoding~\cite{11521048}.
However, low-complexity digital precoding that explicitly
exploits the sparsity of the effective DAFT-domain channel
in XL-MIMO AFDM systems remains insufficiently explored. On the analog-precoding side, frequency-dependent
array responses cause beam squint and array-gain
degradation in wideband systems. Delay-phase
precoding mitigates this effect through joint
delay and phase control~\cite{9735144}, while
joint true-time delay (TTD) and phase shifter (PS) optimization accommodates practical
delay constraints~\cite{10534040}.
Alternative approaches include InFocus, which
uses spatial coding to mitigate wideband beam
misfocus and squint~\cite{Myers2022InFocus}.
For near-field wideband transmission, phase-delay
focusing compensates for frequency-dependent
focal shifts in extremely large antenna
arrays~\cite{Cui2024NearFieldWideband}, while
TTD-based beamforming optimization addresses
the spatial wideband effect in multi-user (MU)
communications~\cite{Wang2025Beamfocusing}. These studies provide important foundations for
wideband beam compensation. In OFDM, each
subcarrier has a fixed nominal frequency,
whereas each AFDM chirp exhibits a time-varying
instantaneous frequency. This distinction
motivates waveform-aware array-response analysis
and compensation design for AFDM.
However, these formulations do not explicitly account for the time-varying frequency trajectories of AFDM chirped subcarriers, motivating compensation designs that maintain array gain throughout the chirp frequency sweeps. \textit{To the best of our knowledge, no existing work has addressed beam-squint mitigation in XL-MIMO AFDM systems, and an AFDM-tailored precoding architecture remains to be developed.}

Therefore, hybrid precoding for XL-MIMO AFDM-ISAC systems involves distinct challenges in the digital and analog domains. In the digital domain, the high dimensionality of XL-MIMO channels and severe DFOs significantly increase the complexity of the effective channel matrix and the associated precoding operations. Although channel sparsity has been exploited to reduce processing overhead in conventional systems\cite{7790909}, it remains largely unexploited in precoding designs for AFDM systems. In the analog domain, TTDs and PSs have been jointly optimized to improve network performance under beam squint~\cite{Zhai2021SSOFDMA}. Nevertheless, conventional OFDM-oriented TTD–PS designs cannot be directly applied to AFDM. In OFDM, each subcarrier is centered at a fixed frequency, allowing beam-squint compensation to be designed over a discrete set of subcarrier frequencies. In contrast, the instantaneous frequency of each AFDM chirp subcarrier varies with time and sweeps across the entire bandwidth. Consequently, the array gain also varies with time and frequency, requiring the analog precoding to satisfy a prescribed minimum-gain requirement over the complete frequency sweep rather than only at a set of fixed subcarrier frequencies. This waveform-dependent requirement makes beam-squint compensation considerably more challenging.
To address these challenges, this work develops a hybrid precoding framework for XL-MIMO AFDM-ISAC systems. In the digital domain, a low-complexity sparsity-aware precoding scheme is proposed to mitigate MUI by exploiting the inherent sparsity of AFDM channels. In the analog domain, an AFDM-tailored beam-compensation scheme is designed to compensate for the time- and frequency-dependent array-gain variations induced by the evolving instantaneous frequencies of the chirp subcarriers, thereby maintaining the required gain over the entire frequency sweep.


The main contributions of this paper are summarized as
follows:
\begin{itemize}
\item We formulate a joint hybrid-precoding problem for XL-MIMO AFDM-ISAC systems that minimizes the sensing  {Cram\'er--Rao} bound (CRB) subject to  {per-user} signal-to-interference-plus-noise ratio (SINR), transmit-power, and  {analog-hardware} constraints. To address the resulting nonconvex problem, an alternating optimization (AO) framework is developed to  {separate} the digital- and analog-precoding  {design tasks}. 
\item For digital precoding, we propose a sparsity preconditioned conjugate gradient (PCG) scheme to mitigate MUI without explicitly inverting the high-dimensional channel matrix.  An  {effective signal-to-noise ratio (eSNR)-based} sparsification criterion is introduced to retain the dominant channel coefficients, enabling a controllable trade-off between computational complexity and communication performance.
\item For analog precoding, we develop an AFDM-tailored architecture combining TTDs and PSs to compensate for the time- and frequency-dependent beam-squint effect. Closed-form TTDs and PSs configurations are derived, while a Taylor-expansion- and S-procedure-based robust formulation guarantees the required array gain over the AFDM frequency sweep. 
\item Extensive simulation results validate the  hybrid precoding framework in terms of bit error rate (BER), sensing CRB and root-mean-square error (RMSE), array gain, computational complexity, and execution time. The results demonstrate the robustness of AFDM against DFOs and Doppler spread and verify that the proposed scheme mitigates MUI and beam squint with substantially lower complexity than the considered benchmark schemes. 
\end{itemize}

The remainder of this paper is organized as follows.
Section~\ref{II} describes the system model and formulates the
hybrid precoding problem. Section~\ref{III} presents the alternating
optimization framework for hybrid precoding.
, develops a sparsity-exploiting PCG algorithm
for digital precoding and analyzes its complexity.
Section~\ref{V} reports simulation results, and Section~\ref{VI}
concludes the paper.
 
Notation: Bold uppercase letters denote matrices and bold lowercase letters denote vectors. For a matrix $\textbf A$, $\textbf A^{\text{T}}$, $\textbf A^\text{H}$, $\textbf A^{-1}$, and Tr($\textbf A$) denote its transpose, conjugate transpose, inverse, and trace, respectively. blkdiag($\textbf H_1, ..., \textbf H_K$) denotes a block diagonal matrix with $\textbf H_1, ..., \textbf H_K$ being its diagonal blocks. The space of $M \times N$ complex matrices
is expressed as $\mathbb{C}^{M \times N}$.

\section{SYSTEM MODEL}
\label{II}
\begin{figure}[t]
\centering
\includegraphics[width=0.45\textwidth]{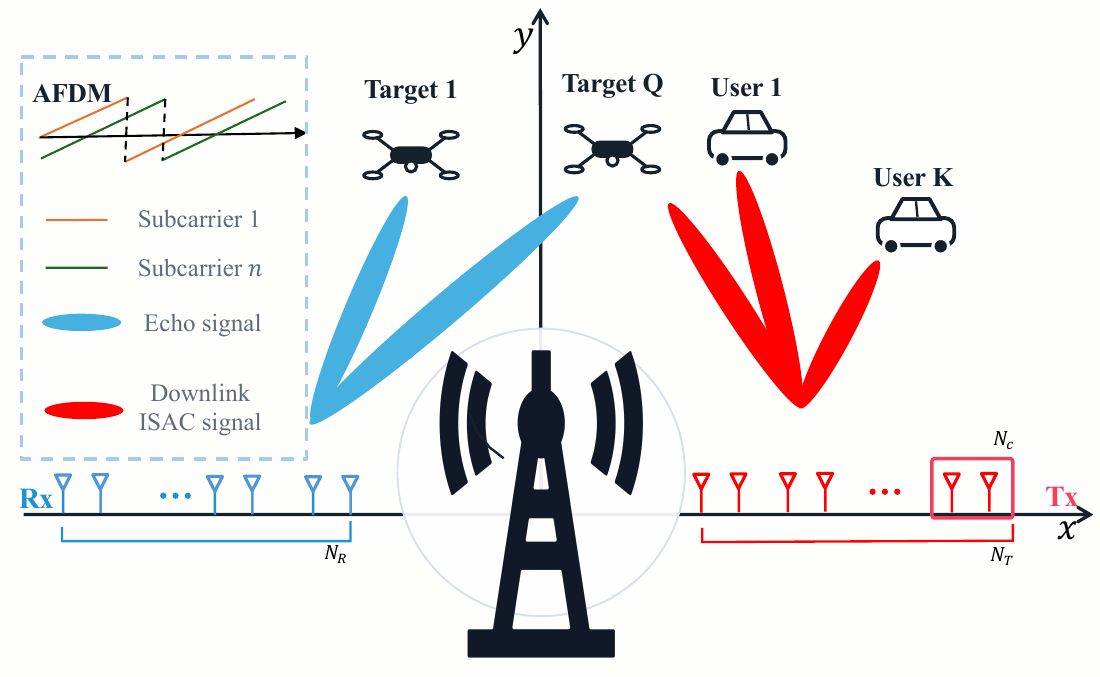}
\caption{ MIMO AFDM  ISAC where the BS is equipped
with modular XL arrays.}
\label{fig:1}
\end{figure}
This section presents the downlink system model for the considered XL-MIMO AFDM-ISAC system, as illustrated in \figureref{fig:1}. The base station (BS) is equipped with $N_{\text{T}}$ transmit antennas and $N_{\text{R}}$ receive antennas. The transmit antennas form a uniform linear array (ULA), which is partitioned into $C$ subarrays indexed by $\mathcal{C}\triangleq\{1,2,\ldots,C\}$. Each subarray comprises $N_{c}$ antennas and $N_{\text{RF}}$ radio-frequency (RF) chains, yielding $N_{\text{T}}=C N_{c}$. The BS serves $K$ users, each equipped with a single receive
antenna. The total number of receive antennas across all users is therefore $N_{\text{r}}=K$. The BS also senses $T$ targets indexed by
$t\in\{1,2,\ldots,T\}$.

\begin{figure}[t]
\centering
\includegraphics[width=0.195\textwidth]{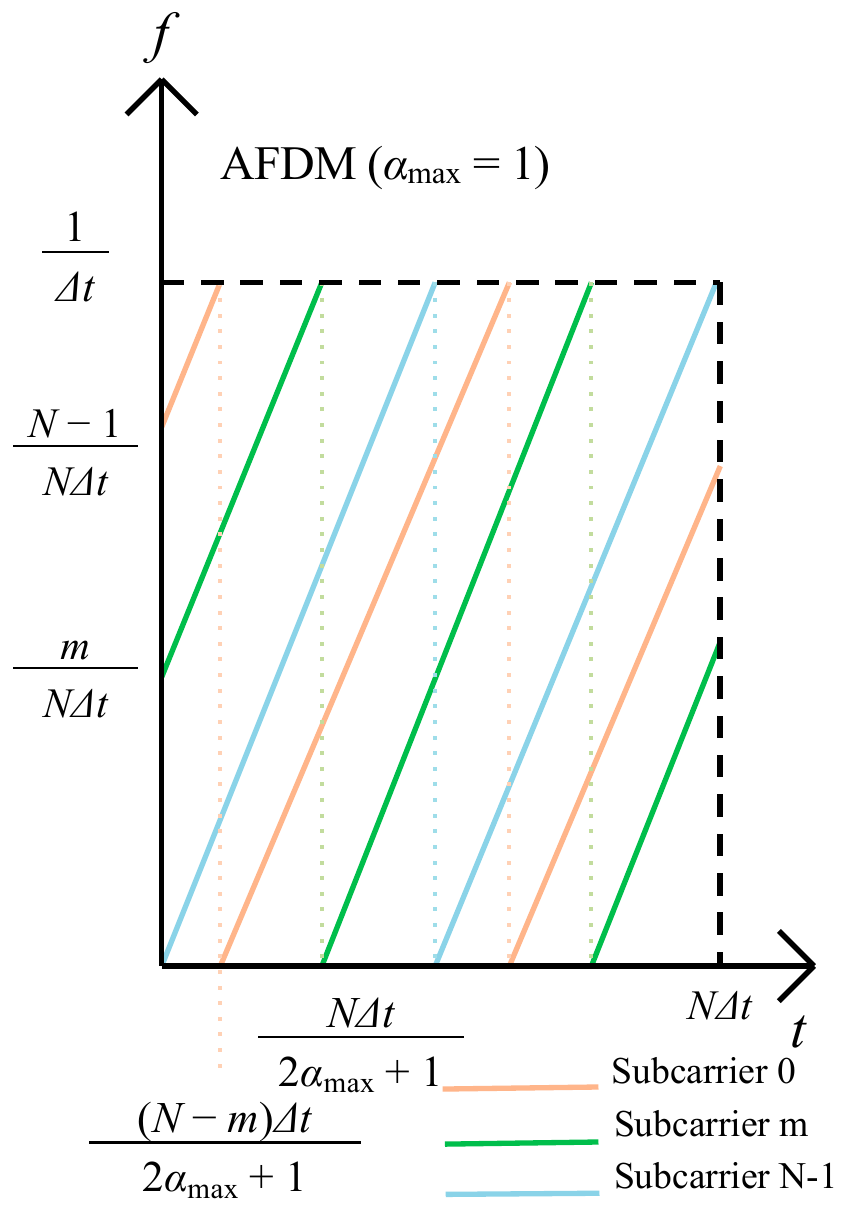}
\caption{Time frequency representation of AFDM subcarriers.}
\label{fig:2}
\end{figure}

We consider an AFDM system with \(N\) chirp subcarriers, where the channel between the BS and user \(k\) is doubly selective and comprises \(P_k\) propagation paths indexed by \(p_k\in\{1,\ldots,P_k\}\). Here,
$l_{p_{k}}\in\{0,1,\ldots,l_{\max}\}$ denotes the delay of the
$p_k$-th path normalized by the sampling interval and is
assumed to be an integer, while $l_{\max}$ denotes the
maximum normalized delay. The affine-domain symbols are transformed into the time domain using the inverse DAFT, followed by the insertion of a chirp-periodic prefix (CPP). The effective DAFT-domain channel matrix associated with the $p_k$-th propagation path of
user $k$ is given by~\cite{AFDMISACCHIRP}
\begin{equation}
    \mathbf{H}_{p_k} \triangleq \mathbf{A} \mathbf{\Gamma}_{\text{CPP}_{p_k}} \mathbf{\Delta}_{f_{p_k}} \mathbf{\Pi}^{l_{p_k}} \mathbf{A}^{\text{H}},
\label{eq:1}
\end{equation}
where the matrices $\mathbf{\Pi}^{l_{p_k}}$ and $\mathbf{\Delta}_{f_{p_k}} =\operatorname{diag}\!\left(
e^{-j2\pi f_{p_k} n},\; n=0,1,\ldots,N-1\right)$ represent the   delay and Doppler frequency shift associated with the $p_k$-th path, $\mathbf{A}= \mathbf{\Lambda }_{c_1}^{\text{H}} \mathbf{T}^{\text{H}} \mathbf{\Lambda }_{c_2}^{\text{H}}$ denotes the DAFT matrix, and $\mathbf{\Lambda}_c\triangleq \text{diag}(e^{-j2\pi cn^2},n = 0, 1, ..., N-1),  c\in\{c_1,c_2\}$  with  $c_1$ and $c_2$ represent the AFDM chirp slopes that determine the capability of the system to counteract Doppler and multipath effects. $\mathbf{T}$ denotes the $N \times N$ DFT  matrix with entries  {$[\mathbf{T}]_{m,n} = e^{-j2\pi mn/N} / \sqrt{N}$, where $m,n\in\{0,\ldots,N-1\}$}.
In addition, $\mathbf{\Gamma}_{\text{CPP}_{p_k}}$ is a diagonal phase matrix that models   the CPP compensation to maintain the orthogonality of the chirped subcarriers in high-mobility scenarios\cite{b11}.  \figureref{fig:2}  shows an example of the time-frequency representation of AFDM subcarriers for $c_1= \frac{2}{2N}$. 
Eq.~\eqref{eq:1} can be rewritten as
\begin{equation}
\textbf H_{p_k}[u, w] = \frac{1}{N}  \mathcal{X}(u, w) {\mathcal{J}}_(u, w)
\label{eq:3},
\end{equation}
where $u,w\in\{0,1,\ldots,N-1\}$ denote the indices of the received and transmitted DAFT-domain symbols, respectively. The functions $\mathcal X(u,w)$ and $\mathcal J(u,w)$ are defined as
\begin{equation}
\begin{aligned}
 &\mathcal{X}(u, w) = e^{j\frac{2\pi}{N}(Nc_1l_{p_k}^2-wl_{p_k}+Nc_2(w^2-u^2))}\\
 &\mathcal{J}(u, w) = \frac{e^{-j2\pi(u+d_{p_k}- w+\beta_{p_k})}-1}{e^{-j\frac{2\pi}{N}(u+d_{p_k}- w+\beta_{p_k})}-1}\\
         \end{aligned}
         \tag{4}  
\label{eq:4},
\end{equation}
where the Doppler shift normalized by the subcarrier spacing is expressed as $v_{p_k}=\alpha_{p_k}+\beta_{p_k}$, $\alpha_{p_k}\in\mathbb{Z}$ denotes the integer
component of the Doppler shift of the $p_k$-th path
normalized by the subcarrier spacing, with $|\alpha_{p_k}|\leq\alpha_{\max}$, and $\beta_{p_k}\in(-1/2,1/2]$ denote its integer and fractional components, respectively. With $2Nc_1\in\mathbb{Z}$, the corresponding effective integer shift in the DAFT domain is defined as
\begin{equation}
d_{p_k} \triangleq (\alpha_{p_k}+2Nc_1l_{p_k})_N,
\tag{5}
\label{eq:5}
\end{equation}
where $(\cdot)_N$ denotes reduction modulo $N$.

\begin{figure}[!t]
    \centering
    \includegraphics[width=\columnwidth]{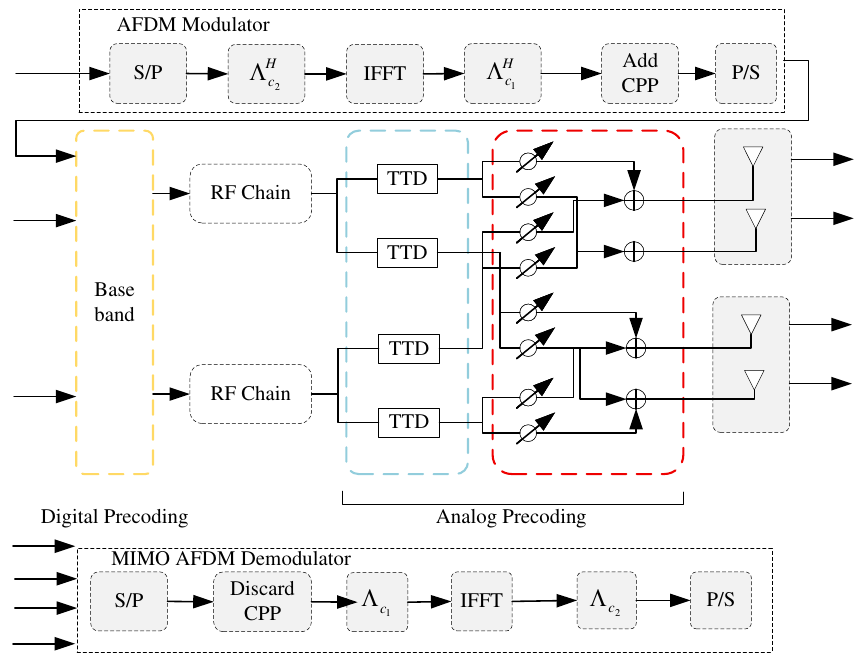}
    \caption{TTDs and PSs based hybrid precoding with AFDM.}
    \label{fig:3}
\end{figure}

\subsection{XL-MIMO AFDM Communication Model}
We first present the DAFT-domain input–output relationship for a generic {single-input single-output (SISO) AFDM} link, before extending it to the MU-MIMO system.  Specifically, the received signal on the \(u\)-th AFDM subcarrier at user \(k\) is expressed as  
\begin{equation}
\begin{aligned}
 y_k(u) =& \sum_{i=1}^{P_k}\sum_{w=0}^{N-1} \frac{1}{N}h_{i}\mathcal{X}(u, w)\times \mathcal{J}(u, w)x_k(w)+n_k(u),
         \end{aligned}
         \tag{6}  
\label{eq:6}
\end{equation}
where $h_{i}$ denotes the path gain and $n_k(u) \sim \mathcal{CN}(0, \sigma_{\text{r}}^2)$ denotes the DAFT-domain noise. Here,     \(x_k(w)\) denotes the \(w\)-th transmitted DAFT-domain symbol of user \(k\), which contributes to the \(u\)-th received symbol \(y_k(u)\) through the coupling induced by the doubly selective channel. The effective MIMO-AFDM matrix is given  as
\begin{equation}
\mathbf{H}_{\mathrm{MIMO},k} =[\mathbf{H}^{k,1},\dots , \mathbf{H}^{k,N_{\mathrm T}}],
\tag{7}
\label{eq:7}
\end{equation}
where \(\mathbf H_{\mathrm{MIMO},k}\in\mathbb C^{N\times NN_{\text{T}}}\) denoting the channel matrix associated with user \(k\). $\mathbf{H}^{\text{r,t}}$ denotes the channel matrix between  the $r$-th receive antenna and the $t$-th transmit antenna, i.e., 
\begin{equation}
\begin{aligned}
\textbf H^{\text{r,t}} = \sum_{i=1}^{P_k}h_{i}^{(r,t)}\textbf H_{i}
         \end{aligned},
         \tag{8}  
\label{eq:8}
\end{equation}
where $h_{i}^{(r,t)}$ denotes the channel gain of the $i$-th path between the $r$-th RA and the $t$-th TA.


Following the
subarray-based XL-MIMO signal model in \cite{b32},
the received signal at user $k$ can be expressed as 

    \begin{equation}
    \begin{aligned}
    \mathbf{y}_{k}
   & ={}
    \sum_{c=1}^{C}
    \mathbf{H}_{\mathrm{MIMO},k}^{c}
    \mathbf{F}_{\mathrm{RF}}^{c}
    \mathbf{F}_{\mathrm{BB},k}^{c}
    \mathbf{s}_{k}\\&+
    \sum_{\substack{j=1\\j\neq k}}^{K}
    \sum_{c=1}^{C}
    \mathbf{H}_{\mathrm{MIMO},k}^{c}
    \mathbf{F}_{\mathrm{RF}}^{c}
    \mathbf{F}_{\mathrm{BB},j}^{c}
    \mathbf{s}_{j}
    +\mathbf{n}_{k},
    \end{aligned}
    \tag{11}
    \label{eq:11}
    \end{equation}
where $\mathbf H_{\mathrm{MIMO},k}^{c}
\in\mathbb C^{N\times NN_c}$ denotes the effective
DAFT-domain channel matrix from transmit subarray $c$
to user $k$. The analog precoding matrix is \(\mathbf F_{\mathrm{RF}}=[({\mathbf F}_{\mathrm{RF}}^1)^{\text{T}},\ldots,({\mathbf F}_{\mathrm{RF}}^C)^{\text{T}}]\in\mathbb C^{NN_{\text{T}}\times NCN_{\mathrm{RF}}}\),  \(\mathbf F_{\mathrm{RF}}^c\in\mathbb C^{NN_{\text{T}}\times NN_{\mathrm{RF}}}\). The digital precoding matrix is \(\mathbf F_{\mathrm{BB}}=[\mathbf F_{\mathrm{BB},1},\ldots,\mathbf F_{\mathrm{BB},K}]\in\mathbb C^{NCN_{\mathrm{RF}}\times NN_{\text{r}}}\), where \(\mathbf F_{\mathrm{BB},k}=[\mathbf F_{\mathrm{BB},k}^1,\ldots,\mathbf F_{\mathrm{BB},k}^C]^{\mathrm T}\) and \(\mathbf F_{\mathrm{BB},k}^c\in\mathbb C^{NN_{\mathrm{RF}}\times N}\).

In wideband systems, conventional PSs apply frequency-independent phase shifts, which give rise to beam squint across subcarriers. To mitigate this effect, we adopt a joint TTD–PS hybrid precoding architecture, as illustrated in Fig. \ref{fig:3}, in which the TTDs provide frequency-dependent delay compensation while the PSs perform flexible phase adjustment.

Specifically, each RF chain is connected to
$M_{\mathrm{TTD}}$ TTD units, with each TTD unit feeding
$N_{\mathrm{PS}}$ PSs. Each TTD applies a delay $\tau\in[0,\tau_{\max}]$, where
$\tau_{\max}$ is the maximum supported delay. At a physical
frequency $f$, the resulting phase factor is $e^{-j2\pi f\tau}$.
The overall analog precoding \(\mathbf{F}_{\mathrm{RF}}\)
can be expressed in terms of the precoding at the
\(N\) frequency points as
\(\mathbf{F}_{\mathrm{RF}}
\triangleq
\operatorname{blkdiag}\left(
\mathbf{F}_{\mathrm{RF},1},\ldots,
\mathbf{F}_{\mathrm{RF},N}\right)\),
$\mathbf{F}_{\mathrm{RF},n}
=
\left[
\left(\mathbf{F}_{\mathrm{RF},n}^{1}\right)^{\mathrm T},
\ldots,
\left(\mathbf{F}_{\mathrm{RF},n}^{C}\right)^{\mathrm T}
\right]^{\mathrm T}$. Similarly, the analog precoding for subarray \(c\) is
\(\mathbf{F}_{\mathrm{RF}}^c
\triangleq
\operatorname{blkdiag}\left(
\mathbf{F}_{\mathrm{RF},1}^c,\ldots,
\mathbf{F}_{\mathrm{RF},N}^c\right)\).
Accordingly, the analog beamforming matrix at the
\(n\)-th frequency point is expressed as

\begin{equation}
\mathbf{F}_{\mathrm{RF},n}
=
\mathbf{F}_{\mathrm{PS}}
\mathbf{F}_{\mathrm{TTD},n},
\tag{12}
\end{equation}
and
\begin{equation}
\begin{aligned}
&\textbf{F}_{\text{PS}}=\frac{1}{\sqrt{N_{\text{T}}}}[\textbf{X}_1, \textbf{X}_2, ..., \textbf{X}_{CN_{\text{RF}}}]\in{\mathbb{C}^{{N_{\text{ps}}N_{c}}\times M_{\text{TTD}}CN_{\text{RF}}}}\\
&\textbf{F}_{\text{TTD},n}=\text{blk}(e^{-j2\pi f_n \tau_1}, e^{-j2\pi f_n \tau_2}, ..., e^{-j2\pi f_n \tau_{CN_{\text{RF}}}}),   
\end{aligned}
\tag{13}  
\end{equation}
where $\mathbf{X}_\upsilon
=
\operatorname{blk}
\left(
e^{j2\pi\mathbf{x}_{1}^{\upsilon}},
e^{j2\pi\mathbf{x}_{2}^{\upsilon}},
\dots,
e^{j2\pi\mathbf{x}_{M_{\mathrm{TTD}}}^{\upsilon}}
\right)
\in
\mathbb{C}^{N_{\mathrm{PS}}N_{\mathrm{c}}
\times M_{\mathrm{TTD}}}$
denotes the PS matrix associated with the $\upsilon$-th RF chain,
where $\upsilon\in\{1,2,\ldots,N_{\mathrm{RF}}\}$.
The vector
$\mathbf{x}_{\nu}^{\upsilon}
=
[x_{1,\nu}^{\upsilon},x_{2,\nu}^{\upsilon},\dots,
x_{N_{\mathrm{PS}},\nu}^{\upsilon}]^{\mathrm{T}}
\in\mathbb{R}^{N_{\mathrm{PS}}\times1}$
collects the phase shifts of the PSs connected to the
$\nu$-th TTD, and
$\nu\in\{1,2,\ldots,M_{\mathrm{TTD}}\}$.
Its $\omega$-th element, $x_{\omega,\nu}^{\upsilon}$, denotes the
phase shift applied by the corresponding PS, where
$\omega\in\{1,2,\ldots,N_{\mathrm{PS}}\}$.
Moreover,
$\boldsymbol{\tau}^{\upsilon}
=
[\tau_{1}^{\upsilon},\tau_{2}^{\upsilon},\dots,
\tau_{M_{\mathrm{TTD}}}^{\upsilon}]^{\mathrm{T}}
\in\mathbb{R}^{M_{\mathrm{TTD}}\times1}$
collects the TTD values associated with the $\upsilon$-th RF chain,
whose $\nu$-th element is denoted by $\tau_{\nu}^{\upsilon}$.

In XL-MIMO systems, different portions of the array may observe
different propagation paths, and the channel responses across
antennas can be spatially correlated.  To  {capture spatial non-stationarity and correlation}, the channel is modeled as

\begin{equation}
\begin{aligned}
{(\textbf H_{\text{MIMO},k}^c)}^{\text{T}} = \sqrt{ \Bar \Omega_{k}^c}(\Theta_{k}^c)^{\frac{1}{2}}{({\bar{\textbf H}_{\text{MIMO},k}}^c)}^{\text{T}}
         \end{aligned},
         \tag{14}
\end{equation}
where \(\bar{\mathbf{H}}_{\mathrm{MIMO},k}^{c}\) denotes the far-field channel matrix between user \(k\) and the \(c\)-th subarray,and
\begin{equation}
\begin{aligned}
\Theta_{k}^c = (\textbf D_{k}^c)^{\frac{1}{2}}\textbf R_{k}^c(\textbf D_{k}^c)^{\frac{1}{2}}
         \end{aligned},
         \tag{15}  
\end{equation}
where \(\mathbf{D}_{k}^{c}\in\mathbb{C}^{NN_{c}\times NN_{c}}\)
is a diagonal visibility-region indicator matrix whose entries characterize the spatial non-stationarity of the channel \cite{b12}. Moreover,
\(\mathbf{R}_{k}^{c}\in\mathbb{C}^{NN_{c}\times NN_{c}}\)
denotes the spatial correlation matrix of user \(k\) associated with the \(c\)-th subarray. The received signal is jointly determined by the digital precoding and analog precoding. 

Assuming i.i.d. Gaussian data symbols, the instantaneous downlink SINR
of user $k$ is derived from the received signal model by treating the
MUI and noise as effective interference, as given
in Eq.~\eqref{eq:16}. This SINR is then
used to evaluate the achievable rate of the  hybrid precoding framework.

\begin{align}
        \text{SINR}_{k} = \frac{|\sum_{c=1}^C{\mathbf{H}_{\text{MIMO},k}^c}\mathbf{F}_{\text{RF}}^c\mathbf{F}_{\text{BB},k}^c|^2}{\sum_{j\neq k}^{K}|\sum_{c=1}^{C}{\textbf H_{\text{MIMO},k}^{c}}\textbf{F}_{\text{RF}}^c\textbf{F}_{\text{BB},j}^c|^2+\sigma_{k}^2}.
        \tag{16}
        \label{eq:16}
\end{align}
\subsection{XL-MIMO AFDM Sensing Model}
We consider far-field sensing in the XL-MIMO AFDM-ISAC system.
The echo signal received at the BS is expressed as
\begin{equation}
\begin{aligned}
     \textbf Y &= \sum_{t=1}^{T} \xi_{\text{t}}\textbf a_{\text{r}}(\psi_t)\textbf a_{\text{t}}^{\text{T}}(\psi_t)\textbf x+ \textbf n = \sum_{t=1}^{T} \xi_{\text{t}}\textbf A(\psi_t)\textbf x+ \textbf n ,
\end{aligned}
\tag{17}
\end{equation}
where $\xi_t$ denotes the path-loss-weighted complex reflection coefficients associated with target $t$, $\mathbf{n}\in\mathbb{C}^{N_{\mathrm{R}}\times 1}$ denotes the additive white Gaussian noise (AWGN) vector with zero mean and covariance matrix $\mathbf{R}_{N}$. The vectors $\mathbf{a}_{\mathrm{r}}(\psi_t)\in\mathbb{C}^{N_{\mathrm{R}}\times 1}$ and $\mathbf{a}_{\mathrm{t}}(\psi_t)\in\mathbb{C}^{NN_{\mathrm{T}}\times 1}$ denote the receive and transmit steering vectors associated with target $t$, respectively, and are given by
\begin{equation}
\begin{aligned}
\mathbf{a}_{\mathrm{r}}(\psi_t)
&=
\frac{1}{\sqrt{N_{\mathrm{R}}}}
\left[
1,e^{-j\pi\sin\psi_t},\ldots,
e^{-j\pi(N_{\mathrm{R}}-1)\sin\psi_t}
\right]^{\mathrm{T}},\\
\mathbf{a}_{\mathrm{t}}(\psi_t)
&=
\frac{1}{\sqrt{N_{\mathrm{T}}}}
\left[
1,e^{-j\pi\sin\psi_t},\ldots,
e^{-j\pi(N_{\mathrm{T}}-1)\sin\psi_t}
\right]^{\mathrm{T}}.
\end{aligned}
\tag{18}
\end{equation}

To evaluate the sensing accuracy, the CRB is employed as it provides a theoretical lower bound for the mean square error of any unbiased parameter estimate. Following the methodology in \cite{b45}, the directions of multiple targets are estimated in an alternating manner within multi-target tracking scenarios. Consequently, the CRB is expressed as

\begin{equation}
\begin{aligned}
      {\text{\text{CRB}}} &= \frac{1}{2|\xi_{t}|^2}(\textbf {Tr}((\textbf F_{\text{RF}}\textbf F_{\text{BB}})^{\text{H}}\dot{\textbf A}_t^{\text{H}}\textbf R_N^{-1}\dot{\textbf A}\textbf F_{\text{RF}}\textbf F_{\text{BB}}))^{-1}, 
\end{aligned}
\tag{19}\label{eq:19}
\end{equation}
where $\dot{\mathbf A}_t
=
\frac{\partial\mathbf A(\psi_t)}{\partial\psi_t}
=
\dot{\mathbf a}_{\mathrm r}(\psi_t)
\mathbf a_{\mathrm t}^{\mathrm T}(\psi_t)
+
\mathbf a_{\mathrm r}(\psi_t)
\dot{\mathbf a}_{\mathrm t}^{\mathrm T}(\psi_t)$, $\dot {\textbf a}(\psi_{t})$ denotes the derivative of the steering vector. 
\subsection{Beam Squint Effect}
In a wideband sub-terahertz (sub-THz) XL-MIMO AFDM-ISAC
system, the instantaneous frequency of the \(n\)-th AFDM chirp
subcarrier at time \(t\) is expressed as
\begin{equation}
f_n=f_n^{\prime}+\tilde{f}t,
\tag{20}
\end{equation}
where $f_n'$ denotes the initial frequency of the $n$-th
chirp subcarrier, $\tilde{f}=2c_1/(\Delta t)^2$ is the chirp
rate determined by the AFDM parameter $c_1$, $\Delta t$
denotes the sampling interval, and $t$ denotes time.

For the \(p_k\)-th propagation path, let \(\Phi_{p_k}\) denote
the physical departure angle and define
\(\theta_{p_k}=\sin\Phi_{p_k}\) as the corresponding normalized
spatial-direction parameter at the center frequency \(f_{\mathrm c}\).
Assuming half-wavelength antenna spacing
\(d=c_0/(2f_{\mathrm c})\), where \(c_0\) is the speed of light,
the frequency-dependent spatial-direction parameter of the
\(n\)-th chirp subcarrier is given by
\[
\theta_{n,p_k}
=
\frac{2df_n}{c_0}\sin\Phi_{p_k}
=
\zeta_n\theta_{p_k},
\]
where $\zeta_n
=
\frac{f_n}{f_{\mathrm c}}
=
\frac{f_n^{\prime}+\tilde{f}t}{f_{\mathrm c}}$ denotes the normalized frequency ratio. Accordingly, the
normalized array-gain magnitude associated with the \(n\)-th
chirp subcarrier and the \(p_k\)-th path is expressed as
\begin{equation}
\begin{aligned}
g_{n,p_k}(t)
&=
\frac{1}{N_{\mathrm T}}
\left|
\sum_{m=0}^{N_{\mathrm T}-1}
e^{jm\pi[\theta_{n,p_k}-\theta_{p_k}]}
\right|\\&=
\left|
\frac{
\sin\!\left(
\frac{\pi N_{\mathrm T}}{2}
[\theta_{n,p_k}-\theta_{p_k}]
\right)
}{
N_{\mathrm T}
\sin\!\left(
\frac{\pi}{2}
[\theta_{n,p_k}-\theta_{p_k}]
\right)
}
\right|,
\end{aligned}
\tag{21}
\label{eq:21}
\end{equation}
where $\theta_{n,p_k}-\theta_{p_k}
=
\frac{f_n'+\tilde f t-f_c}{f_c}\,\theta_{p_k}.$ Eq.~\eqref{eq:21} characterizes the array gain before beam-squint compensation. To mitigate the time-varying beam squint induced by the AFDM chirp frequency sweep, beam-squint compensation is addressed through the subsequent TTDs and PSs analog precoding design, whose resulting precoding matrix is incorporated into the overall hybrid precoding.

\subsection{Problem Formulation}
In this paper, we jointly design $\mathbf{F}_{\mathrm{RF}}$ and
$\mathbf{F}_{\mathrm{BB}}$ to minimize the sensing CRB while
satisfying the total transmit-power budget, the per-user SINR
requirements, and the analog-hardware constraints. The resulting optimization problem is formulated as

\begin{subequations}
\begin{align}
      \underset{\textbf F_{\text{RF}}, \textbf  F_{\text{BB}}}{\min}  \underset{}{}\  &\frac{1}{2|\xi_{t}|^2}(\textbf {Tr}(({\textbf F_{\text{RF}}}{\textbf F_{\text{BB}}})^{\text{H}}{\dot{\textbf A}_t}^{\textbf{H}}\textbf R_N^{-1}\dot{\textbf A}\textbf F_{\text{RF}}\textbf F_{\text{BB}}))^{-1}\tag{22}  
\label{eq:22}\\
      \text{s.t.} \quad & ||\sum_{c=1}^{C}\textbf F_{\text{RF}}^c\textbf F_{\text{BB}}^c|| =\widetilde{P}
      \tag{22a}  
\label{eq:22a}\\
&     \text{SINR}_k \geq \text{SINR}_{\text{th}},\forall k \in \{1, 2, \dots, K\}\label{eq:22b} \tag{22b}\\
    & \mathbf{F}_{\mathrm{RF}}^c \in \mathcal{F}, \quad \forall c \in \mathcal{C}\label{eq:22c}\tag{22c},
\end{align}
\end{subequations}
where constraint  \eqref{eq:22a} specifies the total transmit-power budget,
while \eqref{eq:22b} imposes the communication requirement of each user.
Constraint (22c) restricts each subarray analog precoding
to the constant-modulus feasible set $\mathcal F$.
Specifically, $\mathcal F$ denotes the set of block-diagonal
analog precoding matrices whose per-frequency blocks
$\mathbf F_{\mathrm{RF},n}^{c}
=\mathbf F_{\mathrm{PS}}^{c}\mathbf F_{\mathrm{TTD},n}^{c}
$ satisfy
\[
\left|[\mathbf F_{\mathrm{RF},n}^{c}]_{a,b}\right|
=\frac{1}{\sqrt{N_{\mathrm T}}},
\quad \forall n,a,b.
\]

Eq.~\eqref{eq:21} characterizes the array gain before
beam-squint compensation. To mitigate this gain degradation,
we jointly design the PS phases and TTD delays. The compensated
gain depends on the combined analog precoding matrix
$\mathbf F_{\mathrm{PS}}^{c}\mathbf F_{\mathrm{TTD},n}^{c}$.
Constraint~\eqref{eq:22c} ensures that this matrix satisfies
the constant-modulus requirement, while the TTD delay range
is specified by the subsequent delay constraints.

Problem \eqref{eq:22} is nonconvex because the digital and analog
precodings are coupled in the objective and the SINR
constraints, and the analog precoding is subject to
nonconvex hardware constraints. We adopt an AO framework
that alternately updates the digital precoding with the
analog precoding fixed and updates the analog precoding
with the digital precoding fixed. The resulting digital
and analog precoding subproblems are formulated below.

\noindent\textit{1) Digital Precoding Subproblem}

In the digital domain, we focus on optimizing the digital precoding $\mathbf{F}_{\text{BB}}$ for a fixed analog precoding $\mathbf{F}_{\text{RF}}$. Accordingly, the original problem in \eqref{eq:22} can be simplified as
\begin{subequations}
\begin{align}
\max_{\mathbf{F}_{\text{BB}}} \quad & \text{Tr} \left( \mathbf{F}_{\text{BB}}^{\text{H}} \mathbf{\Phi} \mathbf{F}_{\text{BB}} \right) \tag{23}\label{eq:23} \\
\text{s.t.} \quad & \|\sum_{c=1}^{C}\mathbf{F}_{\text{BB}}^c\|_{\text{F}}^2 = \frac{CN_{\text{RF}}}{N_{\text{T}}}\widetilde{P}, \tag{23a}\label{eq:23a} \\
& \text{SINR}_k \geq \text{SINR}_{\text{th}},\forall k \in \{1, 2, \dots, K\}\tag{23b} \label{eq:23b},
\end{align}
\end{subequations}
where $\mathbf{\Phi} \triangleq \mathbf{F}_{\text{RF}}^{\text{H}} \dot{\mathbf{A}}^{\text{H}} \mathbf{R}_N^{-1} \dot{\mathbf{A}} \mathbf{F}_{\text{RF}}$. Given the specific structure of $\mathbf{F}_{\text{RF}}$, each of its non-zero elements scales a corresponding row of $\mathbf{F}_{\text{BB}}$. Consequently, this yields

\begin{equation}
\|\sum_{c=1}^{C}\textbf F_{\text{RF}}^c\textbf F_{\text{BB}}^c\|_{\text{F}}^2 = \frac{N_{\text{T}}}{CN_{\text{RF}}}\|\sum_{c=1}^{C}\mathbf{F}_{\text{BB}}^c\|_{\text{F}}^2. \tag{24}\label{eq:24}
\end{equation}

In the digital domain, the high dimensionality of the AFDM channel leads to considerable computational complexity. Although existing optimization methods, such as that in \cite{b45}, can address the digital precoding problem, they often incur substantial computational overhead in large-scale systems. To overcome this limitation, we propose a low-complexity digital precoding scheme that exploits the inherent sparsity of the AFDM channel in the following section.

\noindent\textit{2)  Analog Precoding Subproblem}

With the digital precoding $\mathbf{F}_{\mathrm{BB}}$ fixed,
problem \eqref{eq:22} reduces to the following analog precoding optimization problem:

\begin{align}
 \max_{\mathbf{F}_{\text{RF}}} \quad & \text{Tr}\left(\mathbf{F}_{\text{RF}}^{\text{H}} \mathbf{Z} \mathbf{F}_{\text{RF}} \mathbf{B}\right)\tag{25}\label{eq:25}\\
\text{s.t.} \quad & \eqref{eq:22c},\nonumber
\end{align}
where
$\mathbf{Z}
=
\dot{\mathbf{A}}^{\mathrm{H}}
\mathbf{R}_{N}^{-1}
\dot{\mathbf{A}}$
and
$\mathbf{B}
=
\mathbf{F}_{\mathrm{BB}}
\mathbf{F}_{\mathrm{BB}}^{\mathrm{H}}$. Here, $\dot{\mathbf A}$ is the derivative defined below
Eq.~\eqref{eq:19}.
Let $\mathbf{F}_{\mathrm{opt},n}$ denote the unconstrained
optimal analog precoding corresponding to the $n$-th frequency
point. Directly solving problem \eqref{eq:25} under the coupled
PS and TTD hardware constraints and the time-varying frequency
profile of AFDM is computationally intractable. Therefore, we
adopt a hardware-constrained approximation that minimizes the
average Frobenius-norm distance between
$\mathbf{F}_{\mathrm{opt},n}$ and the realizable analog precoding
$\mathbf{F}_{\mathrm{PS}}\mathbf{F}_{\mathrm{TTD},n}$ over all
frequency points, yielding
\begin{align}
    \min_{\mathbf{F}_{\mathrm{PS}}, \mathbf{F}_{\mathrm{TTD},n}} & \frac{1}{N}\sum_{n=1}^{N} \big\| {\mathbf{F}}_{\text{opt},n} - \mathbf{F}_{\mathrm{PS}}\mathbf{F}_{\mathrm{TTD},n} \big\|_{\text{F}}^2 \label{eq:26}\tag{26} \\
    \text{s.t.} \quad & 0 \le \tau_{\nu}^{\upsilon} \le \tau_{\max}, \quad \forall s, m \tag{26a} \label{eq:26a}\\
    & \mathbf{F}_{\mathrm{PS}}\mathbf{F}_{\mathrm{TTD},n} \in \mathcal{F}, \tag{26b} \label{eq:26b}
\end{align}
where the constraints \eqref{eq:26a} dictate the restricted range of time delay values per TTD device.

In the analog domain, the time-varying frequency profile of AFDM induces time-varying beam squint and corresponding array-gain fluctuations. To address this challenge, we develop a joint TTD–PS analog precoding scheme to compensate for beam squint and maintain the required array gain over the entire frequency sweep, as detailed in the following section.

\section{Proposed Design}
\label{III}

This section details the digital and analog precoding design of the proposed hybrid precoding scheme within the optimization framework established in the preceding section. The aim is to reduce the computational burden of the high-dimensional AFDM channel and mitigate the time-varying beam squint. First, the inherent sparsity of the AFDM channel is exploited to sparsify \(\mathbf{H}\), upon which PCG-based digital precoding is applied to suppress MUI at a substantially reduced complexity. Furthermore, a joint TTD–PS analog precoding scheme is developed to compensate for beam squint, where the S-procedure is employed to ensure the required array gain over the entire frequency sweep. The complexity of the resulting scheme is then analyzed and compared with existing methods.
\subsection{Sparsity-Exploiting Low Complexity
Digital Precoding}
\noindent\textit{1) Sparse Channel Based on \text{eSNR}}
\begin{figure}[!t]
\centering
\begin{minipage}{0.2\textwidth} 
    \centering
    \includegraphics[width=\linewidth]{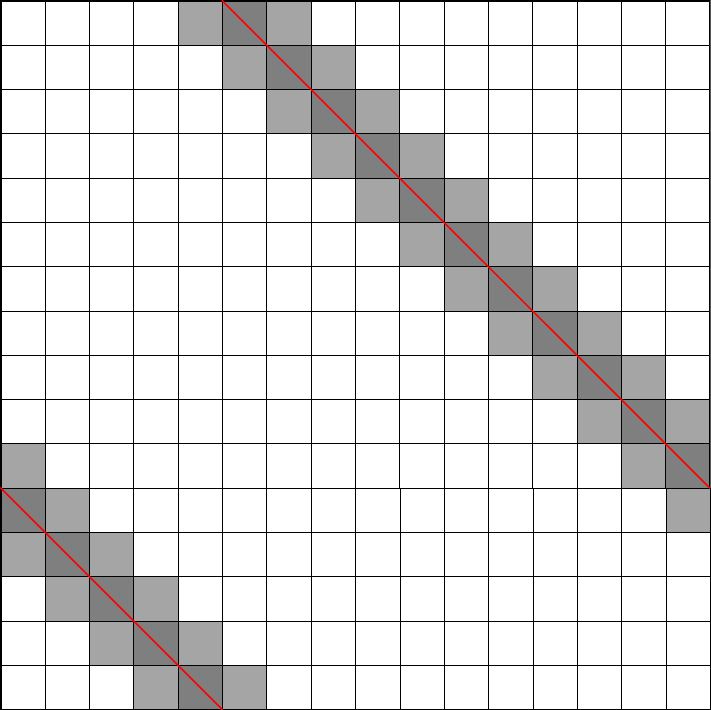} 
    \subcaption{Message propagation of a one-path channel.}
    \label{fig:4a}
\end{minipage}
\begin{minipage}{0.2\textwidth}
    \centering
    \includegraphics[width=\linewidth]{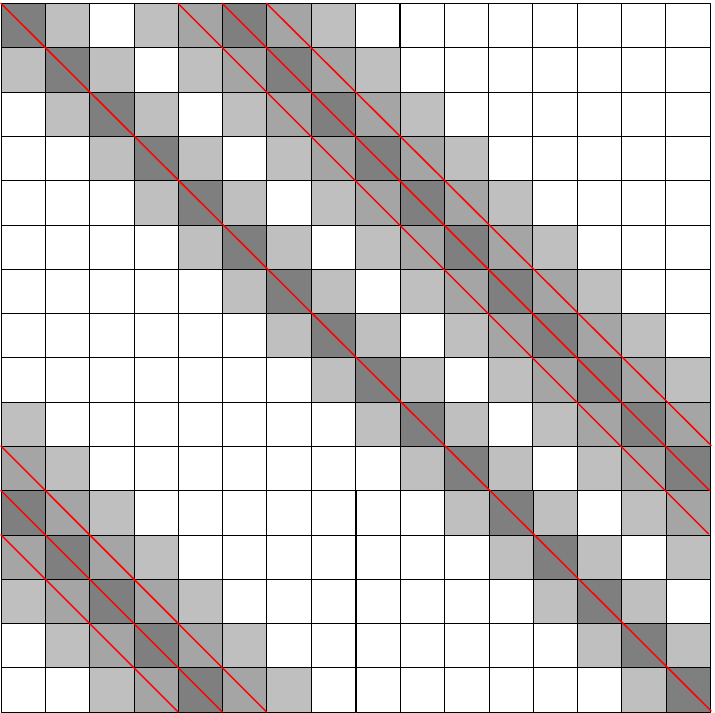}
    \subcaption{Message propagation of a two-paths channel.}
    \label{fig:4b}
\end{minipage}
\caption{Channel block representation of AFDM channel sparsity characteristics.}
\label{fig:4}
\end{figure}

In XL-MIMO AFDM-ISAC systems, the complexity of PCG-based precoding is dominated by the number of non-zero entries in the channel matrix $\mathbf{H}$. This overhead can therefore be reduced by sparsifying $\mathbf{H}$, since many of its non-zero entries have negligible magnitude and contribute little to the error-rate performance. To this end, an eSNR based sparse channel approach is proposed to identify the significant non-zero elements required for message propagation. Fig.~\ref{fig:4} shows an example of one-path and two-path channels, with the selected entries for message propagation identified by the eSNR criterion. The eSNR is determined for every element to serve as a selection threshold. Specifically, an $\text{eSNR}$ is computed for the entry associated with each cyclic shift, and the entry is retained in the sparsified matrix  only if its eSNR exceeds a prescribed threshold $\text{eSNR}_{\text{th}}$, i.e..

\begin{equation}
\text{eSNR}_{s} = 10 \log_{10} \frac{G_{s}}{N_0} \geq \text{eSNR}_{\text{th}}, \quad 0 \leq s \leq N-1,
\label{eq:27}
\tag{27}
\end{equation}
where $\text{eSNR}_{\text{th}}$ represents the threshold and $\text{eSNR}_{s}$ denotes the ratio at the $s$-th cyclic shift. As illustrated in Fig.~\ref{fig:4}, the entries retained by the eSNR criterion are highlighted  with the red lines. For instance, the element at $p=5$ in Fig.~\ref{fig:4a} and the elements at the $s = 0, 4, 5, 6$ cyclic shifts in Fig.~\ref{fig:4b} are included in the sparsified matrix. The threshold $\text{eSNR}_{\text{th}}$ thus governs a trade-off between complexity and performance, namely, that excessive sparsification leads to performance degradation, while insufficient sparsification increases the computational burden. A detailed evaluation of the threshold eSNRth is presented in Section \ref{V}.

\noindent\textit{2) Digital Precoding Based on Sparse Channel }

The sparsified AFDM channel matrix obtained using the eSNR
criterion in Eq.~\eqref{eq:27} contains substantially fewer
nonzero elements than the original channel matrix. To exploit
this sparsity and avoid overheadly explicit matrix inversion,
we employ the PCG algorithm for digital precoding.
Specifically, for a fixed analog precoding, we impose an ideal
symbol-recovery condition requiring the noiseless received
signal to equal the desired symbol vector $\mathbf{s}$,
thereby suppressing MUI. This condition is expressed as the
following linear system:
\begin{equation}
\begin{aligned}
\sum_{c=1}^{C}
\mathbf H_{\mathrm{MIMO}}^{c}
\mathbf F_{\mathrm{RF}}^{c}
\mathbf F_{\mathrm{BB}}^{c}
\mathbf s
=
\mathbf s.
\end{aligned}
\tag{28}\label{eq:28}
\end{equation}

The objective function employed in the PCG algorithm is given as
\begin{align}
     \mathcal{F}_{\textbf{F}_{\text{RF}}^c\textbf F_{\text{BB}}^c} =\sum_{c=1}^{C}\frac{1}{2}(\textbf{F}_{\text{RF}}^c\textbf F_{\text{BB}}^c\textbf{s})^{\text{H}}\textbf H_{\text{MIMO}}^c \textbf{F}_{\text{RF}}^c\textbf F_{\text{BB}}^c\textbf{s}
 -(\textbf{F}_{\text{RF}}^c\textbf F_{\text{BB}}^c\textbf{s})^{\text{H}}\textbf s 
\tag{29} . 
\end{align}

The gradient and Hessian are respectively given by

\begin{equation}
\begin{aligned}
\dot{\mathcal F}_{\mathbf x^c}
=
\mathbf H_{\mathrm{MIMO}}^c\mathbf x^c-\mathbf s.
\end{aligned}
\tag{30}
\label{eq:30}
\end{equation}
\begin{equation}
\begin{aligned}
\ddot{\mathcal F}_{\mathbf x^c}
=
\mathbf H_{\mathrm{MIMO}}^c.
\end{aligned}
\tag{31}
\label{eq:31}
\end{equation}

Based on the gradient in Eq.~\eqref{eq:30} and Eq.~\eqref{eq:31}, the initial search direction is chosen as the negative gradient evaluated at $\mathbf x_0^c$, i.e.,
\begin{equation}
\begin{aligned}
\mathbf P_0^c
=
\mathbf s
-
\mathbf H_{\mathrm{MIMO}}^c\mathbf x_0^c.
\end{aligned}
\tag{32}
\end{equation}

Then, at the $t$-th iteration, the residual between the desired signal and
the current estimate is calculated as
\begin{equation}
\begin{aligned}
\mathbf r_t^c
=
\mathbf s
-
\mathbf H_{\mathrm{MIMO}}^c\mathbf x_t^c.
\end{aligned}
\tag{33}
\end{equation}

To ensure conjugacy with respect to
$\mathbf H_{\mathrm{MIMO}}^c$, the search direction at the
$t$-th iteration is obtained by removing from
$\mathbf r_t^c$ its components along all previous search directions,
and is expressed as
\begin{equation}
\begin{aligned}
\mathbf P_t^c
=
\mathbf r_t^c
-
\sum_{i<t}
\frac{
(\mathbf P_i^c)^{\mathrm H}
\mathbf H_{\mathrm{MIMO}}^c
\mathbf r_t^c
}{
(\mathbf P_i^c)^{\mathrm H}
\mathbf H_{\mathrm{MIMO}}^c
\mathbf P_i^c
}
\mathbf P_i^c.
\end{aligned}
\tag{34}
\end{equation}

Once the conjugate search direction has been obtained, the
corresponding step size is selected to minimize the objective
function along $\mathbf P_t^c$, yielding
\begin{equation}
\begin{aligned}
\alpha_t^c
&=
\frac{
(\mathbf P_t^c)^{\mathrm H}
\left(
\mathbf s-
\mathbf H_{\mathrm{MIMO}}^c\mathbf x_t^c
\right)
}{
(\mathbf P_t^c)^{\mathrm H}
\mathbf H_{\mathrm{MIMO}}^c
\mathbf P_t^c
}
=
\frac{
(\mathbf P_t^c)^{\mathrm H}\mathbf r_t^c
}{
(\mathbf P_t^c)^{\mathrm H}
\mathbf H_{\mathrm{MIMO}}^c
\mathbf P_t^c
}.
\end{aligned}
\tag{35}\label{eq:35}
\end{equation}

Finally, the solution is updated along the current search direction as
\begin{equation}
\begin{aligned}
\mathbf x_{t+1}^c
=
\mathbf x_t^c
+
\alpha_t^c\mathbf P_t^c.
\end{aligned}
\tag{36}\label{eq:36}
\end{equation}

The above procedure is repeated until the residual norm satisfies the prescribed convergence criterion. Since the dominant operations in each iteration are sparse matrix--vector multiplications involving $\mathbf H_{\mathrm{MIMO}}^c$, the sparsification in Eq.~\eqref{eq:35} substantially reduces the digital-precoding complexity.
\begin{algorithm}[t]
\caption{PCG-Based Sparse Digital Precoding}
\label{algorithm1}
\renewcommand{\algorithmicrequire}{\textbf{Input:}}
\renewcommand{\algorithmicensure}{\textbf{Output:}}
\begin{algorithmic}[1]

\REQUIRE Channel matrix $\mathbf H_j$, analog precoding
$\mathbf F_{\mathrm{RF}}$, eSNR threshold
$\mathrm{eSNR}_{\mathrm{th}}$, maximum iteration number $T_{\mathrm P}$,
and tolerance $\varepsilon$.
\ENSURE Digital precoding Eq.~\eqref{eq:36}.

\STATE Channel   $\mathbf H \Leftarrow$
Eq.~\eqref{eq:8} 
\STATE Obtain $\mathbf F_{\mathrm{RF}}$.
\STATE Obtain the sparsified channel  Eq.~\eqref{eq:27}.
\STATE Form the sparse linear system
$\mathbf A\mathbf x=\mathbf b\Leftarrow$ Eq.~\eqref{eq:28}.
\STATE Initialize $\mathbf x_0$, $\mathbf r_0=\mathbf b-\mathbf A\mathbf x_0$,
and $\mathbf P_0=\mathbf r_0$.

\FOR{$t=0$ to $T_{\mathrm P}-1$}
    \STATE Update $\mathbf x_{t+1}$ according to the PCG $\Leftarrow$ Eq.~\eqref{eq:30}--\eqref{eq:36}.
    \IF{$\|\mathbf r_{t+1}\|_2\leq\varepsilon$}
        \STATE \textbf{break}
    \ENDIF
\ENDFOR

\RETURN $\mathbf x_{t+1}$.
\end{algorithmic}
\end{algorithm}

Thresholding negligible channel coefficients produces a sparse channel
matrix. Conventional ZF precoding \cite{b12} remains computationally
expensive because it requires high-dimensional matrix inversion, which
may also suffer from numerical instability. In contrast, PCG avoids
explicit inversion and mainly involves sparse matrix--vector products.
Its complexity therefore depends primarily on the number of nonzero
entries and the iteration count, allowing channel sparsification to
significantly reduce the computational overhead.
\subsection{Beam-Squint Compensation}

\textit{1) \ TTD–PS Design and Operating Range} 

For the optimization problem in \eqref{eq:26}, each unit-modulus entry is fully characterized by its phase. Thus, the problem can be equivalently transformed into the phase domain, which circumvents the non-convex constant-modulus constraint \eqref{eq:26b}. Denote $\gamma_{\omega,\nu}^p = ((\nu-1)N_{\text{TDD}} + \omega - 1)\theta_{p_k}$ as the spatial phase progression on the $p_k$-th path, and define the normalized delay phase as $\vartheta_\nu^{p} = 2f_c \tau_{p}^{\nu}$. Problem \eqref{eq:26} is then rewritten  as
\begin{align}
    \min_{\{x_{\omega,\nu}^{p}\}, \{\vartheta_m^{p}\}} & \frac{1}N \sum_{n=1}^N \sum_{p=1}^{P} \sum_{\nu=1}^{M_{\text{TTD}}} \sum_{\omega=1}^{N_{\text{PS}}} \left| x_{\omega,\nu}^{p} - \zeta_n \vartheta_\nu^{p} + \zeta_n \gamma_{\omega,\nu}^p \right|^2 \tag{37}\label{eq:37} \\
    \text{s.t.} \quad & 0 \le \vartheta_\nu^{p} \le \vartheta_{\max}, \quad \forall  \nu, \tag{37a}\label{eq:37a}
\end{align}
where $\vartheta_{\max} = 2f_c \tau_{\max}$, $\tau_{\max}$ denotes the maximum time delay that can be
provided by each TTD device. Problem \eqref{eq:37} decouples the highly coupled analog precoding design into independent subproblems, which can be solved separately.

\textit{Optimal Closed-Form Solution:} 
The approximated convex problem  \eqref{eq:37} yields  an elegant closed-form solution for the joint design of PSs and TTDs.  By analyzing the Karush–Kuhn–Tucker conditions of the approximate convex problem \eqref{eq:37}, the optimal PS and TTD values are obtained respectively as follows.

The optimal phase-shifter and true-time-delay settings are given, respectively.
\begin{equation}
\begin{aligned}
   & (x_{\omega,\nu}^{p})^* = 
    \begin{cases} 
    \frac{N_{\text{PS}} - 2\omega + 1}{2}\theta_{p_k}, & \text{if } 0 \le \theta_{p_k} \le \frac{4f_c \tau_{\max}}{(2\nu-1)N_{\text{PS}}-1} \\
    \vartheta_{\max} - \gamma_{\omega,\nu}^p, & \text{otherwise},
    \end{cases}\\
  &  (\tau_{\nu}^{p})^* = 
    \begin{cases} 
    \frac{(2\nu-1)N_{\text{PS}}-1}{4f_c}\theta_{p_k}, & \text{if } 0 \le \theta_{p_k} \le \frac{4f_c \tau_{\max}}{(2\nu-1)N_{\text{PS}}-1} \\
    \tau_{\max}, & \text{otherwise}.
    \end{cases}
\end{aligned}
  \tag{38}
    \label{eq:38}
\end{equation}

We now discuss the design insights offered by the proposed joint TTD–PS optimization. Based on Eq.~\eqref{eq:38}, the
condition for avoiding delay saturation is given by
\begin{equation}
\frac{(2\nu - 1)N_{\text{PS}} - 1}{4f_c}\theta_{p_k} \leq \tau_{\max}.
\tag{39}\label{eq:39}
\end{equation}

For a given hardware configuration, $N_{\mathrm T}$,
$M_{\mathrm{TTD}}$, and $\tau_{\max}$ are fixed during
precoding. Eq.~\eqref{eq:39} determines the range of
departure angles that can be supported without delay clipping.
Conversely, for a prescribed angular range, we assess candidate
configurations before deployment by evaluating the upper bound
on $N_{\mathrm T}$ and the minimum required $\tau_{\max}$.
We also determine the minimum $M_{\mathrm{TTD}}$ needed to meet
the prescribed array-gain threshold over the AFDM frequency sweep.

\textit{Upper Bound on the Transmit Antenna Count:}
For given $M_{\mathrm{TTD}}$ and $\tau_{\max}$,
\eqref{eq:39} gives an upper bound on $N_{\mathrm T}$
for the prescribed angular range.
\begin{equation}
    N_{\text{T}} \le \frac{M_{\text{TTD}}}{2\nu-1} + \frac{4M_{\text{TTD}}}{(2\nu-1)} \frac{1}{\theta_{p_k}} f_c \tau_{\max}, \forall p,\nu.
    \tag{40}\label{eq:40}
\end{equation}

To ensure that Eq.~\eqref{eq:40} holds for all paths and TTD units,
we take the minimum of its upper bound over $p_k$ and $\nu$.
This minimum is attained at $\nu=M_{\mathrm{TTD}}$
and the largest positive $\theta_{p_k}$, yielding
\begin{align}
    N_{\text{T}} &\le \min_{l,m} \left( \frac{M_{\text{TTD}}}{2\nu-1} + \frac{4M_{\text{TTD}}}{(2\nu-1)} \frac{1}{\theta_{p_k}} f_c \tau_{\max} \right) \nonumber \\
    &= \frac{M_{\text{TTD}}}{2M_{\text{TTD}}-1} + \frac{4M_{\text{TTD}}}{(2M_{\text{TTD}}-1)} \frac{1}{\max_{p_k} \theta_{p_k}} f_c \tau_{\max}. \tag{41}
\end{align}

\textit{Minimum Required Delay Capability:}
For given $N_{\mathrm T}$ and $M_{\mathrm{TTD}}$,
\eqref{eq:39} gives the minimum value of $\tau_{\max}$
required to avoid delay clipping over the prescribed angular range.
\begin{equation}
    \tau_{\max} \ge \theta_{p_k} \frac{(2\nu-1)N_{\text{T}} - M_{\text{TTD}}}{4M_{\text{TTD}}} \frac{1}{f_c}, \forall p,\nu. \tag{42}
\end{equation}

This condition must hold for all paths and TTD units.
Taking the largest required delay over $p_k$ and $\nu$ gives
\begin{align}
    \tau_{\max} &\ge \max_{p,\nu} \left( \theta_{p_k} \frac{(2\nu-1)N_{\text{T}} - M_{\text{TTD}}}{4M_{\text{TTD}}} \frac{1}{f_c} \right) \nonumber \\
    &= (\max_{p_k} \theta_{p_k}) \frac{(2M_{\text{TTD}}-1)N_{\text{T}} - M_{\text{TTD}}}{4M_{\text{TTD}}} \frac{1}{f_c}. \tag{43}
\end{align}

\textit{Minimum Required TTD Count per RF Chain:}
The total power consumption of the TTDs and PSs in the
analog precoding is
$P_{\mathrm{total}}
= N_{\mathrm{RF}}M_{\mathrm{TTD}}P_{\mathrm{TTD}}
+ N_{\mathrm{RF}}N_{\mathrm T}P_{\mathrm{PS}}$,
where $P_{\mathrm{TTD}}$ and $P_{\mathrm{PS}}$ denote the
power consumption of a single TTD and a single PS, respectively.
For fixed $N_{\mathrm{RF}}$ and $N_{\mathrm T}$, the power
consumption increases with $M_{\mathrm{TTD}}$. We therefore
determine the minimum $M_{\mathrm{TTD}}$ required to meet the
array-gain threshold throughout the AFDM frequency sweep
over the prescribed angular range. The resulting configuration
must also satisfy the delay feasibility condition in Eq.~\eqref{eq:39}.

\begin{subequations}
\begin{align}
M_{\text{TTD}}^*= &\underset{M_{\text{TTD}}}{\text{min}} \ M_{\text{TTD}}     \label{eq:44}     \tag{44} \\
s.t.&\ \text{sin}(\frac{\frac{N_{\text{T}}(\theta_{n,p_k}-\theta_{p_k})}{M_{\text{TTD}}}}{\frac{N_{\text{T}}\text{sin}(\theta_{n,p_k}-\theta_{p_k})}{M_{\text{TTD}}}})\geq g_0.   \tag{44a}\label{eq:44a}
         \end{align}
\end{subequations}

Applying a second-order Taylor expansion to the array gain in \eqref{eq:44a}, the beam gain is approximated as $g = 1 + \frac{1}{6} \left( 1 - \frac{N_{\text{T}}^2}{M_{\text{TTD}}^2} \right) (\theta_{p_k})^2$. Following the derivation in \cite{10534040}, the minimum gain threshold   and the required number of TTDs $M_{\text{TTD}}$ satisfy

\begin{equation}
\begin{aligned}
&g_0\leq 1+\frac{1}{6}(1-\frac{N_{\text{T}}^2}{M_{\text{TTD}}^2})(\frac{\pi}{2}\frac{f_n'+\tilde{f}t-f_{\text{c}}}{f_{\text{c}}})^2\underset{p}{\text{max}}(\theta_{p_k})^2\\
&M_{\text{TTD}}\geq \sqrt{\frac{N_{\text{T}}^2}{1+\frac{6(1-g_0)}{(\frac{\pi}{2}\frac{f_n'+\tilde{f}_{\text{t}}-f_{\text{c}}}{f_{\text{c}}})^2}\underset{p}{\text{max}}(\theta_{p_k})^2}}.
         \end{aligned}
         \tag{45}  
\end{equation}

A moderate gain threshold $g_0$ requires only a small number of TTDs, whereas a  large $M_{\text{TTD}}$ would lead to hardware redundancy, as the design objective is to satisfy the minimum total gain requirement. However, the instantaneous frequency of AFDM varies over time, so the beam gain fluctuates accordingly. To address this issue, we employ the S-procedure to identify the critical time instant where the beam gain reaches its minimum value.

\textit{2) \ S-Procedure-Based Robust Array-Gain Optimization} 

According to the S-procedure, for the quadratic functions
$f_i(\mathbf{x})
=\mathbf{x}^{\mathrm H}\mathbf{A}_i\mathbf{x}
+2\operatorname{Re}\{\mathbf{b}_i^{\mathrm H}\mathbf{x}\}
+c_i,\quad i\in\{1,2\},$
we consider the implication $f_1(\mathbf{x})\geq0\ $, $f_2(\mathbf{x})\geq0$.

The instantaneous frequency $f_n(t)$ lies within the
considered frequency interval, i.e.,
$f_{\min}\leq f_n(t)\leq f_{\max}$. Accordingly, its deviation from the
center frequency is bounded by half of the considered frequency
interval, i.e.,
$\frac{f_{\max}-f_{\min}}{2}-f_n(t)\geq0$.

To facilitate the subsequent optimization, we first rewrite
the CRB objective in \eqref{eq:22}. Since the CRB is the
reciprocal of a positive quantity, minimizing it is equivalent
to maximizing its denominator. By introducing the transmit
covariance matrix
$\mathbf{T}=\mathbf{F}\mathbf{F}^{\mathrm H}$, where
$\mathbf{F}=\mathbf{F}_{\mathrm{RF}}\mathbf{F}_{\mathrm{BB}}$,
and using the cyclic property of the trace, the denominator
can be written as
$2|\xi_q|^2\operatorname{Tr}(\mathbf{T}\mathbf{B})$.
Thus, retaining the original constraints, the optimization
problem can be expressed as
\begin{subequations}
\begin{align}
\underset{\mathbf T}{\operatorname{max}}
\quad&
2|\xi_q|^2
\operatorname{Tr}
\left(
\mathbf T\mathbf B
\right)
\tag{46}\label{eq:46}
\\
\mathrm{s.t.}\quad&
\eqref{eq:22a},\nonumber
\end{align}
\end{subequations}
where
$\mathbf B
=
\dot{\mathbf A}^{\mathrm H}
\mathbf R_N^{-1}
\dot{\mathbf A}$. For notational simplicity, we define

\begin{equation}
a
=
\operatorname{Tr}
\left(
\mathbf T\mathbf B
\right).
\tag{47}
\end{equation}

The quadratic constraint can then be written as and the transmit covariance matrices involved in the above expression
are given by
\begin{equation}
\mathbf T
=
\sum_{k=1}^{K}\mathbf T_k,
\tag{48}
\end{equation}
where
$\mathbf T_k
=
\sum_{k=1}^{K}\sum_{c=1}^{C}
\mathbf F_{\mathrm{RF}}^c
\mathbf F_{\mathrm{BB},k}^c
(\mathbf F_{\mathrm{RF}}^c
\mathbf F_{\mathrm{BB},k}^c)^{\mathrm H}$.

Since the instantaneous frequency of the AFDM signal varies with time, each chirp subcarrier sweeps across a frequency interval over the symbol duration, and the corresponding beamforming gain fluctuates accordingly. To guarantee the sensing performance
against such frequency variations, we introduce an auxiliary
variable $z$ to characterize the minimum achievable gain. Based on
problem~\eqref{eq:46}, the formulation is written
as
\begin{subequations}
\begin{align}
\underset{\mathbf T}{\operatorname{max}}
\quad&
z
\tag{49}
\\
\mathrm{s.t.}\quad&
z\leq\mathbf G(\theta,f),
\quad
f_{\min}\leq f\leq f_{\max},
\tag{49a}\label{eq:49a}\\
&
\eqref{eq:22a}.
\nonumber
\end{align}
\end{subequations}

The constraint in \eqref{eq:49a} must hold for every instantaneous frequency within the operating band and thus constitutes a semi-infinite constraint. However, directly enforcing \eqref{eq:49a} is challenging, since it amounts to an infinite number of inequality constraints imposed on a nonlinear array-gain function, which cannot be handled by standard convex solvers. We therefore
approximate the nonlinear array-gain function by a second-order
Taylor expansion around the center frequency $f_0$. The resulting
quadratic surrogate allows its minimum over the entire continuous
frequency interval to be determined analytically; constraining this
minimum to exceed the prescribed threshold ensures that the gain
requirement is satisfied at every frequency point under the Taylor
approximation, given by
\begin{equation}
\begin{aligned}
\mathbf G(\theta,f)
&={}
\mathbf G(\theta,f_0)
+
\nabla\mathbf G(\theta,f_0)(f-f_0)
\\
&+
\frac{1}{2}
\nabla^2\mathbf G(\theta,f_0)(f-f_0)^2,
\end{aligned}
\tag{50}
\end{equation}
where $\nabla \mathbf G(\theta,f)$ is the first-order derivative
of $\mathbf G(\theta,f)$ with respect to $f$, with its expression
given by
\begin{equation}
\nabla\mathbf G(\theta,f)
=
\operatorname{Re}
\left\{
\operatorname{Tr}
\left(
\mathbf T
\frac{\partial\mathbf B}{\partial f}
\right)
\right\}.
\tag{51}
\end{equation}

Using the fact that the spectral norm is upper-bounded by the
Frobenius norm, the Hessian of $\text {G}(\theta,f)$ satisfies
\begin{equation}
\left\|\nabla^2\mathbf G(\theta,f)\right\|_{\mathrm F}^2
\leq
4\left(\frac{8\pi}{\lambda^2}\right).
\tag{52}
\end{equation}

To construct a quadratic lower bound, we select $\delta_n$
as a uniform upper bound on the magnitude of the second
derivative of $\mathbf G(\theta,f)$ with respect to $f$ over the
considered frequency interval
\begin{equation}
\delta_n
=
4\left(\frac{8\pi}{\lambda^2}\right),
\tag{53}
\end{equation}
where
$-\delta_n\mathbf I\preceq\nabla^2G(\theta,f)
\preceq\delta_n\mathbf I$.
Hence, $\delta_n$ provides a uniform curvature bound on
$\text {G}(\theta,f)$ over the considered frequency uncertainty region.
Accordingly, the second-order Taylor theorem yields the following
quadratic lower bound:
\begin{equation}
\begin{aligned}
z
&\leq\,
\mathbf G(\theta,f_0)
+\nabla\mathbf  G(\theta,f_0)(f-f_0) -\frac{\delta_n}{2}(f-f_0)^2
\\
&\leq\mathbf  G(\theta,f).
\end{aligned}
\tag{54}\label{eq:54}
\end{equation}

For notational simplicity, let
\begin{equation}
x_n=f-f_0,
\quad
x_n^2\leq\Delta f_n^2.
\tag{55}
\end{equation}

Furthermore, define

\begin{equation}
b
=
\nabla\mathbf G(\theta,f).
\tag{56}
\end{equation}

 The robust constraint in Eq.~\eqref{eq:54} can be
compactly expressed as
\begin{equation}
z
\leq
a+bx_n-\frac{\delta_n}{2}x_n^2,
\quad
\forall\,x_n^2\leq\Delta f_n^2.
\tag{57}\label{eq:57}
\end{equation}

Equivalently, Eq.~\eqref{eq:57} can be rewritten as
\begin{equation}
a-z+bx_n-\frac{\delta_n}{2}x_n^2
\geq0,
\quad
\forall\,x_n^2\leq\Delta f_n^2.
\tag{58}
\end{equation}

Following the Taylor approximation, the robust array-gain requirement is expressed as a quadratic constraint with respect to the frequency deviation \(x_n\). Since this constraint must be satisfied for all \(x_n\) within the uncertainty region \(\Delta f_n^2-x_n^2\geq0\), it involves infinitely many inequalities. To obtain a finite-dimensional representation, we apply the S-procedure. Accordingly, the robust quadratic constraint is equivalent to the existence of a nonnegative scalar multiplier \(\mu\geq0\) such that
\begin{equation}
\begin{bmatrix}
\mu-\dfrac{\delta_n}{2}
&
\dfrac{b}{2}
\\[6pt]
\dfrac{b}{2}
&
a-z-\mu\Delta f_n^2
\end{bmatrix}
\succeq
\mathbf 0.
\tag{59}
\label{eq:59}
\end{equation}

By replacing the original semi-infinite constraint with the linear matrix inequality in Eq.~\eqref{eq:59}, the frequency-dependent robust optimization problem can be reformulated as
\begin{subequations}
\begin{align}
\max_{\{\mathbf T_k\},z,\{\mu\}}
\quad&
z
\tag{60}
\\
\mathrm{s.t.}\quad&
\begin{bmatrix}
\mu-\dfrac{\delta_n}{2}
&
\dfrac{b}{2}
\\[6pt]
\dfrac{b}{2}
&
a-z-\mu\Delta f_n^2
\end{bmatrix}
\succeq
\mathbf 0
\tag{60a}
\\
&
\mu\geq0,
\quad
\forall q,n
\tag{60b}
\\
&
\sum_{k=1}^{K}
\operatorname{Tr}(\mathbf T_k)
\leq
\widetilde{P}_{\max}
\tag{60c}
\\
&
\mathbf T_k\succeq\mathbf 0,
\quad
\forall k
\tag{60d}
\\
&
\operatorname{rank}(\mathbf T_k)=1
\quad
\forall k,
\tag{60e}\label{eq:60e}
\end{align}
\end{subequations}
where the rank-one constraint in \eqref{eq:60e} is non-convex. We therefore apply
semidefinite relaxation (SDR) by removing this constraint, thereby
transforming the problem into a tractable semidefinite program.

\subsection{Overall Alternating Optimization and Convergence}

Starting from a feasible precoding pair, the digital
and analog precoding are updated alternately.
At outer iteration $r$, a digital candidate is
computed with $\mathbf{F}_{\mathrm{RF}}^{(r)}$
fixed, followed by an analog candidate with the
updated $\mathbf{F}_{\mathrm{BB}}^{(r+1)}$ fixed.

Let $J(\mathbf{F}_{\mathrm{RF}},
\mathbf{F}_{\mathrm{BB}})$ denote the CRB objective
in \eqref{eq:22}. Each candidate is accepted only
if the resulting pair satisfies
\eqref{eq:22a}--\eqref{eq:22c} and does not
increase $J$; otherwise, the corresponding
precoding is retained. This acceptance rule
accounts for the approximate analog update and gives
\[
\begin{aligned}
&J\!\left(
\mathbf{F}_{\mathrm{RF}}^{(r+1)},
\mathbf{F}_{\mathrm{BB}}^{(r+1)}
\right)\leq
J\!\left(
\mathbf{F}_{\mathrm{RF}}^{(r)},
\mathbf{F}_{\mathrm{BB}}^{(r+1)}
\right)\leq
J\!\left(
\mathbf{F}_{\mathrm{RF}}^{(r)},
\mathbf{F}_{\mathrm{BB}}^{(r)}
\right).
\end{aligned}
\]
Since $J$ is nonnegative, the objective sequence
converges. The outer iterations terminate when
the relative decrease in $J$ falls below a
prescribed tolerance or the maximum iteration
number is reached.

\subsection{Complexity Analysis}

\begin{table}[!t]
\begin{center}  
   \caption{Computational Complexity for Digital Precoding.}  
    \renewcommand{\arraystretch}{2.5}
    \begin{tabular}{c|c|c}  
        \hline  
        \textbf{Algorithm} & \textbf{FLOPs} & \textbf{XL-MIMO AFDM ISAC} \\   
        \hline  
        ZF & $N^2CN_{\text{RF}}^2N_{c}+N^22n^2N_{c}$ & $33792N^2 $\\  
        rKA & $N^2CN_{\text{RF}}^2N_{c}+N_{c}\text{T}_c$ & $13824N^2 $ \\  
        SwoR-rKA & \makecell{$N^2CN_{\text{RF}}^2N_{c}+N_{c}  \text{T}_c$  \\$+ 2N_{c}  n$} & \makecell{$1920N^2$} \\  
        PCG & \makecell{$ N^2CN_{\text{RF}}^2N_{c}+nnz{(\textbf H)}$\\ $+nnz{(\textbf H)} \text{T}$} & \makecell{$3840N^2$} \\ 
        \hline  
    \end{tabular}
   
    \label{tab:1}  
\end{center}
\end{table}

We use conventional ZF precoding~\cite{b12} as a reference
scheme. We also include the randomized Kaczmarz algorithm
(rKA) and its sampling-without-replacement variant
(SwoR-rKA) from~\cite{b31} as iterative baselines. Both
methods use iterative updates to avoid explicit matrix
inversion. The proposed PCG method exploits the sparsity
of the effective DAFT-domain channel matrix to reduce
per-iteration complexity through sparse matrix--vector
multiplications. We compare the FLOP counts per digital
precoding update for all four methods within the same framework. The FLOP counts include the inner iterations
of the iterative methods. For notational simplicity, we define $N_{\mathrm{T}}=m$
and $N_{\mathrm{r}}=n$. According to Table~\ref{tab:1},
the computational complexities of ZF and PCG are
$\mathcal{O}[N^2N_c(N_{\mathrm{RF}}^2+n^2)]$ and
$\mathcal{O}[N^2N_{\mathrm{RF}}^2N_c+
T\,\operatorname{nnz}(\mathbf{H})]$, respectively,
where $T$ denotes the number of PCG iterations and
$\operatorname{nnz}(\mathbf{H})$ denotes the number of
nonzero entries in $\mathbf{H}$.

\begin{figure}[t]
\centering
\begin{minipage}[b]{0.235\textwidth}
    \centering
    \includegraphics[width=\linewidth]{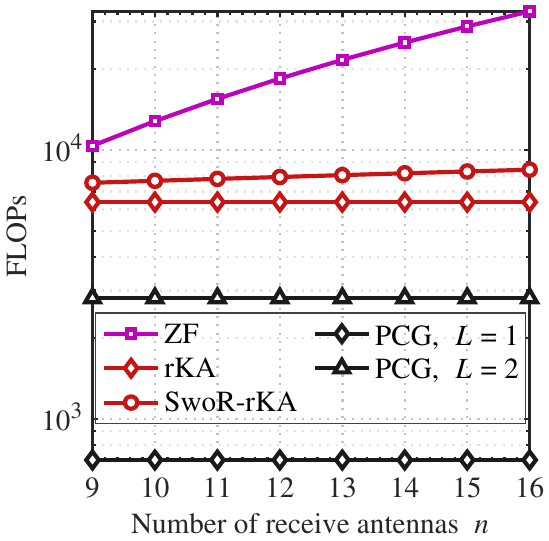}
    \par\vspace{1mm}
    {\footnotesize (a) Complexity}
\end{minipage}%
\hspace{0\textwidth}%
\begin{minipage}[b]{0.24\textwidth}
    \centering
    \includegraphics[width=\linewidth]{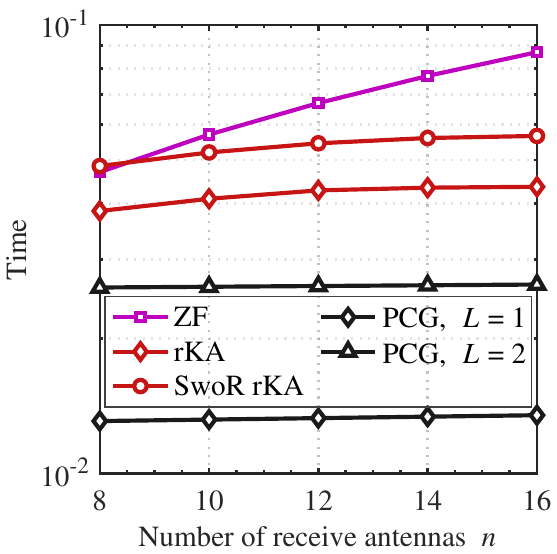}
    \par\vspace{1mm}
    {\footnotesize (b) Time}
\end{minipage}%
\hspace{-0.01\textwidth}%
\caption{FLOPs versus user $n$ for XL-MIMO AFDM ISAC.}
\label{fig:5}
\end{figure}

For $N_{\mathrm{T}}=512$ and $N=256$, Fig.~\ref{fig:5}(a)
compares the FLOP counts for $n\in\{9,\ldots,16\}$. At $n=16$, the proposed PCG scheme with $L=2$ reduces
the FLOP count per digital precoding update by $91.4\%$
relative to ZF.
Under the specified iteration budgets, the rKA and PCG
curves remain approximately flat over the tested range,
whereas SwoR-rKA exhibits a modest increase. The proposed
PCG requires fewer FLOPs than ZF under these
settings. Fig.~\ref{fig:5}(b) presents the execution-time
comparison of the corresponding implementations. In order to further verify the complexity computation of the algorithm, we simulated the running time of the algorithm. \figureref{fig:5}(b) shows that it conforms to our analysis of complexity computation and verifies the computational advantage over the digital precoding.
\section{SIMULATION RESULTS}
\label{V}



In this section, we evaluate the proposed hybrid precoding
scheme for XL-MIMO AFDM-ISAC systems. Communication
performance is evaluated using the BER. For sensing, we
compare the CRB  across precoding schemes
and evaluate the empirical DOA RMSE against the square root
of the CRB. We assess beam-squint compensation using the
effective array gain.

The carrier frequency is $f_c=120$~GHz, and the system bandwidth
is $B=2$~GHz. The BS employs a ULA with
$N_{\mathrm T}=256$ transmit antennas and half-wavelength spacing
$d=\lambda/2\approx1.25$~mm, where $\lambda=c_0/f_c$. The BS serves $K=16$ communication users using $N=2048$ AFDM
subcarriers with a subcarrier spacing of $\Delta f=B/N=976.5625$~kHz.
The maximum radial speed of the communication users is set to
$360$~km/h, corresponding to a maximum one-way Doppler shift of
approximately $40.03$~kHz and a maximum normalized Doppler shift of
$0.04099$. The sensing scenario includes $T=2$ targets with azimuth
angles of $-45^\circ$ and $45^\circ$, measured from the array broadside.
\begin{figure}[!t]
\centering
\begin{minipage}[b]{0.25\textwidth}
    \centering
    \includegraphics[width=\linewidth]{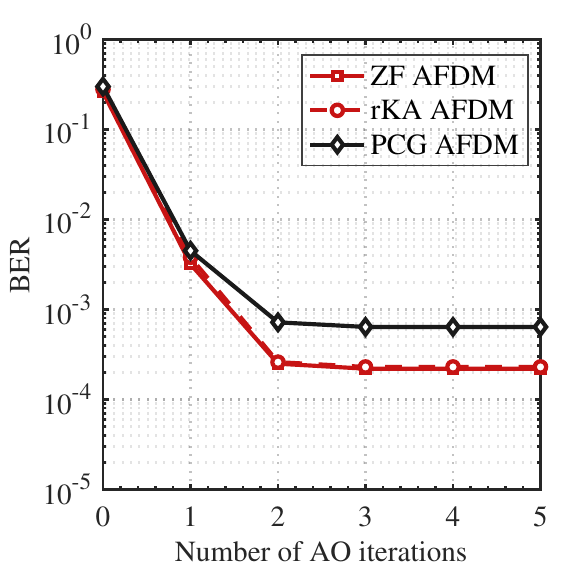}
   \par\vspace{1mm}
{\footnotesize\hspace*{4mm}(a) Iteration}
\end{minipage}%
\begin{minipage}[b]{0.25\textwidth}
    \centering
    \includegraphics[width=\linewidth]{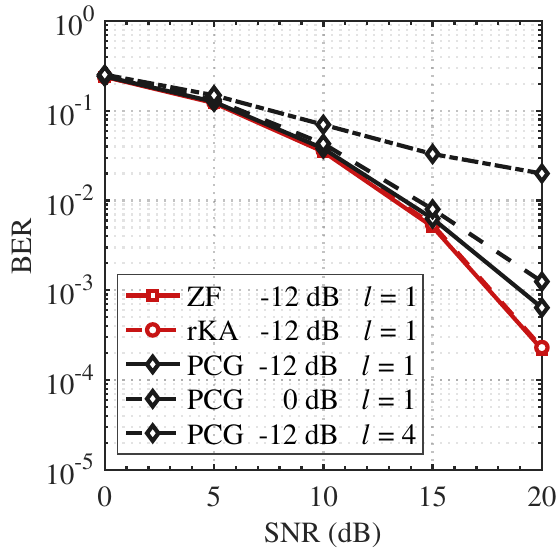}
   \par\vspace{1mm}
{\footnotesize\hspace*{4mm}(b) Different $\text{SNR}$}
\end{minipage}%

\caption{BER versus SNR for spatially precoding AFDM compared
with OFDM.}
\label{fig:6}
\end{figure}

\begin{figure}[t]
\centering

\begin{minipage}[b]{0.245\textwidth}
    \centering
    \includegraphics[width=\linewidth]{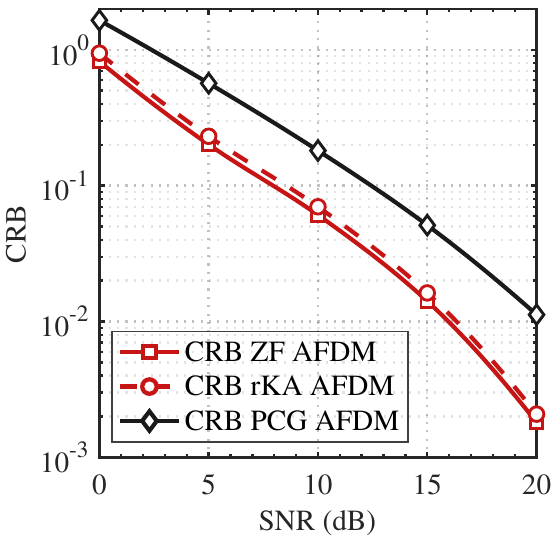}
    \par\vspace{1mm}
    {\footnotesize\hspace*{3mm} (a) Different Precoding}
\end{minipage}%
\hspace{0\textwidth}%
\begin{minipage}[b]{0.24\textwidth}
    \centering
    \includegraphics[width=\linewidth]{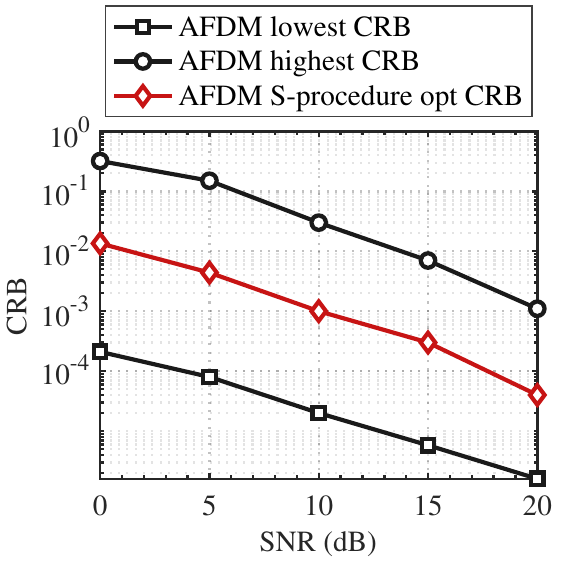}
    \par\vspace{1mm}
    {\footnotesize \hspace*{5mm}(b) Optimization CRB}
\end{minipage}%
\hspace{-0.01\textwidth}%

\caption{ \text{CRB} versus SNR for XL-MIMO ISAC.}
\label{fig:7}
\end{figure}

\begin{figure}[t]
\centering

\includegraphics[width=0.32\textwidth]{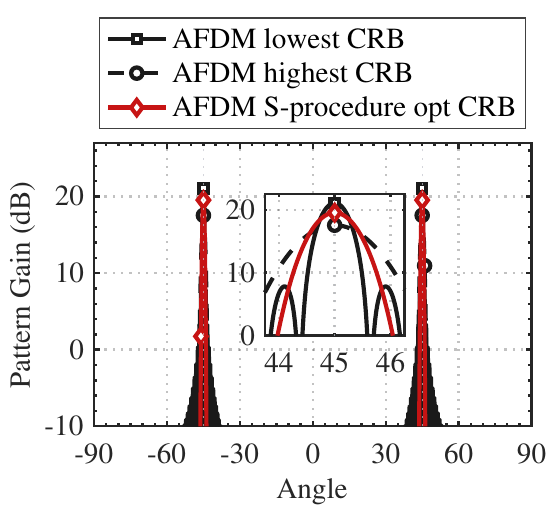}
\caption{ Beam Gain versus hybrid precoding.}
\label{fig:8}
\end{figure}

\begin{figure}[!t]
\centering
\includegraphics[width=0.29\textwidth]{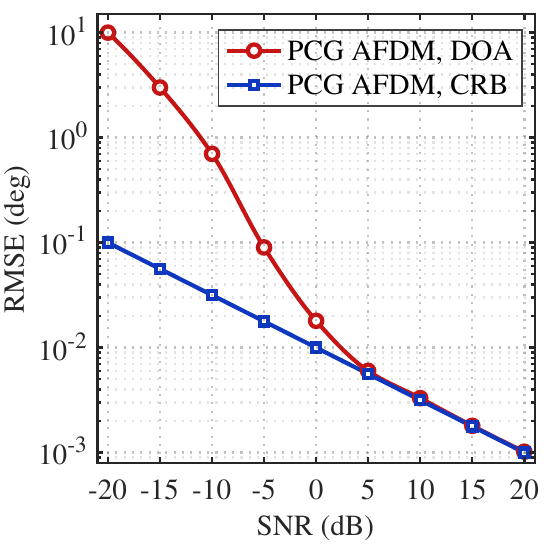}
\caption{Sensing RMSE and CRB versus different $\text{SNR}$.}
\label{fig:9}
\end{figure}

\begin{figure*}[!t]
\centering

\begin{minipage}[b]{0.24\textwidth}
    \centering
    \includegraphics[width=\linewidth]{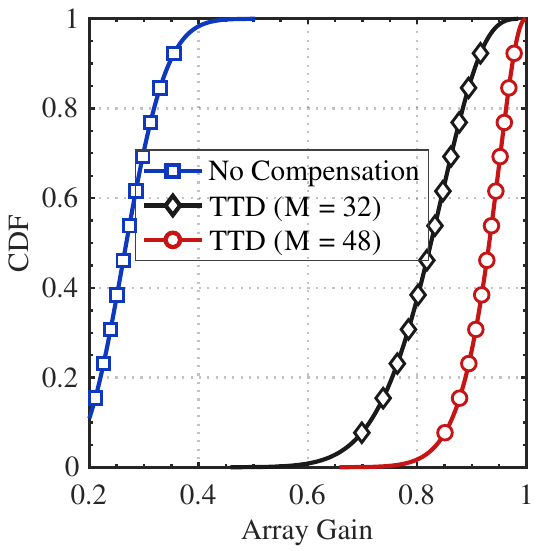}
    \par\vspace{1mm}
    {\footnotesize (a) Different $M_{\text{TDD}}$}
\end{minipage}%
\hspace{0.0125\textwidth}%
\begin{minipage}[b]{0.24\textwidth}
    \centering
    \includegraphics[width=\linewidth]{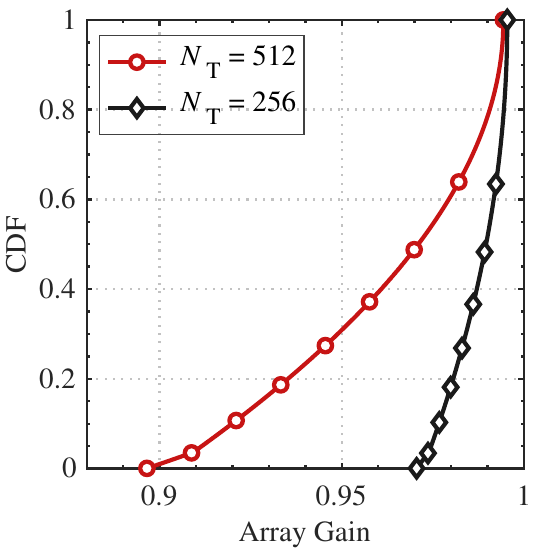}
    \par\vspace{1mm}
    {\footnotesize (b) Different $N_{\text{T}}$}
\end{minipage}%
\hspace{0.0125\textwidth}%
\begin{minipage}[b]{0.24\textwidth}
    \centering
    \includegraphics[width=\linewidth]{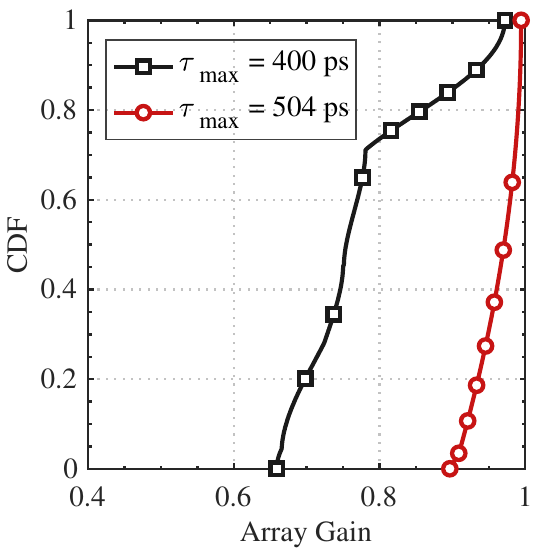}
    \par\vspace{1mm}
    {\footnotesize (c) Different $\tau_{\text{max}}$}
\end{minipage}%
\hspace{0.0125\textwidth}%
\caption{CDF of beam gain for the  hybrid precoding with different number of TTDs.}
\label{fig:10}
\end{figure*}

We first evaluate the BER performance of the ZF~\cite{b12},
rKA~\cite{b31}, and proposed PCG-based hybrid precoding
schemes for AFDM. The BER of all three schemes decreases
rapidly over the first two iterations and then stabilizes,
as shown in Fig.~\ref{fig:6}(a). In the single-path case
with $l=1$, PCG with $\text{eSNR}_{\text{th}}=-12$~dB
exhibits a BER trend similar to those of ZF and rKA. For the same
single-path setting, increasing the sparsity threshold
$\text{eSNR}_{\text{th}}$ from $-12$ to $0$~dB increases the
BER of PCG, particularly at high SNR. A higher threshold
sets more channel entries to zero, which can reduce the
computational cost of sparse matrix--vector products.
Fig.~\ref{fig:6}(b) further shows that, at
$\text{eSNR}_{\text{th}}=-12$~dB, the BER of PCG increases
as the number of propagation paths increases from $l=1$
to $l=4$. The sparsity threshold should therefore be
chosen to balance BER performance and computational
complexity.

We next evaluate the sensing performance of the AFDM hybrid
precoding schemes in terms of the CRB. As shown in
Fig.~\ref{fig:7}(a), the CRBs of the ZF, rKA, and proposed
PCG-based schemes decrease with SNR and remain within one
order of magnitude of one another over the tested SNR range.
Fig.~\ref{fig:7}(b) compares the CRB obtained with the
$\mathcal{S}$-procedure-based design with the minimum and
maximum CRBs observed over the AFDM chirp frequency sweep.
At each tested SNR, the optimized CRB lies between these
two values.

We then examine the effective AFDM beampatterns in
Fig.~\ref{fig:8}. All three cases form distinct main lobes
at the target directions of $-45^\circ$ and $45^\circ$.
At both target angles, the gain of the curve associated
with the $\mathcal{S}$-procedure lies between those of
the two reference curves. The proposed TTD--PS design
uses the $\mathcal{S}$-procedure to account for the
continuous frequency sweep of the AFDM chirps, with the
aim of improving the worst-case array gain in the target
directions.

To verify the accuracy of the DOA estimator, its empirical RMSE is compared with the corresponding CRB over a range of SNR values in Fig.~\ref{fig:9}. In the high-SNR regime, the RMSE closely approaches the CRB, indicating that the estimator attains the fundamental accuracy limit. As the SNR decreases, noise becomes the dominant impairment, resulting in larger angular estimation errors and occasional outliers. Consequently, the gap between the RMSE and the CRB widens in the low-SNR regime.

We evaluate the robustness of the hybrid precoding scheme
under different hardware configurations using the array-gain
CDF in Fig.~\ref{fig:10}. As shown in Fig.~\ref{fig:10}(a),
the median array gain is approximately $0.268$ without
compensation, $0.825$ with $M_{\mathrm{TTD}}=32$, and
$0.932$ with $M_{\mathrm{TTD}}=48$. Thus, the median array
gain with $M_{\mathrm{TTD}}=48$ is approximately $3.5$ times
that of the uncompensated case. Increasing $M_{\mathrm{TTD}}$
from $32$ to $48$ shifts the CDF toward higher array gains
at the cost of increased hardware power consumption.
For a fixed number of TTDs, increasing $N_{\mathrm{T}}$ from $256$ to $512$ enlarges the array aperture and increases the number of antennas driven by each TTD. As a result, the frequency-dependent phase mismatch within each TTD-controlled subarray becomes more pronounced, which aggravates beam squint and reduces the array gain, as depicted in Fig.~\ref{fig:10}(b). In contrast, increasing $\tau_{\max}$ from $400$~ps to $504$~ps extends the delay-compensation range and thus shifts the CDF toward higher array gains, as shown in Fig.~\ref{fig:10}(c). These results highlight the need to jointly configure $N_{\mathrm{T}}$, $M_{\mathrm{TTD}}$, and $\tau_{\max}$.

\section{CONCLUSION}
\label{VI}

An AO framework was developed for hybrid
precoding in XL-MIMO AFDM-ISAC systems to minimize the sensing
CRB subject to transmit-power, per-user SINR, and analog hardware
constraints. For digital precoding, the sparsity of the effective
AFDM channel in the DAFT domain was exploited through eSNR-based
coefficient selection. The digital precoder was then computed
by PCG using sparse matrix--vector products, and explicit
matrix inversion was avoided. For analog precoding, the TTD
delays and PS phases were jointly designed to mitigate beam
squint arising from the continuous frequency sweep of AFDM
chirps. A second-order Taylor approximation and the
$\mathcal{S}$-procedure were used to reformulate the array-gain
requirement as a finite-dimensional constraint. In the numerical
evaluation, fewer FLOPs per digital precoding update were
required than with ZF or rKA, with a $91.4\%$ reduction relative
to ZF and BER trends comparable to those of both schemes.
With beam-squint compensation, a median array gain of
approximately $3.5$ times the uncompensated value was obtained.

\bibliographystyle{IEEEtran} 
\bibliography{references}    

\end{document}